\pdfoutput=1
\RequirePackage{fix-cm}
\documentclass[a4paper,11pt]{article}
\usepackage{jheppub}
\usepackage{amsmath,amssymb,booktabs,array,longtable,slashed,microtype,xurl,xcolor,graphicx}

\usepackage{tikz}
\usepackage[bottom]{footmisc}
\usetikzlibrary{arrows.meta,decorations.markings,decorations.pathmorphing}

\definecolor{faheavy}{RGB}{36,78,110}
\definecolor{fagluon}{RGB}{172,48,38}
\definecolor{favertex}{RGB}{160,102,25}
\definecolor{faspectator}{RGB}{106,61,154}
\tikzset{
  topology/.style={x=1bp,y=1bp,line cap=round,line join=round,
    font=\fontsize{9}{11}\selectfont},
  fermion/.style={postaction={decorate},decoration={markings,
    mark=at position #1 with {\arrow{Stealth[length=2.15pt,width=1.8pt,inset=0.55pt]}}}},
  fermion/.default=0.54,
  heavy/.style={draw=faheavy,line width=1.6bp,fermion},
  light/.style={draw=black,line width=0.65bp},
  gluon/.style={draw=fagluon,line width=0.65bp,decorate,
    decoration={coil,amplitude=2.2bp,segment length=3.2bp,aspect=0.5}},
  panel/.style={anchor=base,align=center,font=\fontsize{12}{14.4}\selectfont},
  source/.style={draw=favertex,fill=favertex!15,line width=0.8bp}
}
\newcommand{\weakvertex}[2]{\fill[favertex] (#1-3.92,#2-3.92) rectangle (#1+3.92,#2+3.92);}
\newcommand{\penguinvertex}[2]{\filldraw[draw=favertex,fill=white,line width=0.8bp]
  (#1-5.6,#2) -- (#1,#2+5.6) -- (#1+5.6,#2) -- (#1,#2-5.6) -- cycle;}
\newcommand{\strongvertex}[2]{\fill[fagluon] (#1,#2) circle (1.41bp);}
\newcommand{\sourcevertex}[2]{\draw[source] (#1,#2) circle (4.5bp);}
\newcommand{\bgfield}[2]{\draw[fagluon,line width=0.9bp] (#1-3.4,#2-3.4) -- (#1+3.4,#2+3.4) (#1-3.4,#2+3.4) -- (#1+3.4,#2-3.4);}
\newcommand{\spectatorlegs}{%
  \draw[heavy] (-58,23) -- (-32,0);
  \draw[heavy] (32,0) -- (58,23);
  \draw[light,fermion] (-32,0) -- (-58,-23);
  \draw[light,fermion] (58,-23) -- (32,0);
  \node[faheavy,anchor=south] at (-58,25) {$b$};
  \node[faheavy,anchor=south] at (58,25) {$b$};
  \node[anchor=north] at (-58,-25) {$\bar s$};
  \node[anchor=north] at (58,-25) {$\bar s$};
}

\newcommand{\as}{a_s}
\newcommand{\MSb}{\overline{\mathrm{MS}}}
\newcommand{\Tr}{\operatorname{tr}}
\newcommand{\eps}{\epsilon}
\title{Penguin-like contributions to bottom-hadron lifetimes at NLO at dimension seven}
\author{Chia-Wei Liu}
\affiliation{Hangzhou Institute for Advanced Study, University of Chinese Academy of Sciences, Hangzhou 310024, China}
\emailAdd{chiaweiliu@ucas.ac.cn}
\abstract{%
We complete the next-to-leading-order (NLO) coefficients of the dimension-seven spectator operators
in bottom-hadron decays. Compared with our previous work
\href{https://arxiv.org/abs/2611.20747}{arXiv:2611.20747}, which calculated only the current--current
operators, we also consider the QCD penguin operators and the weak-vertex eye contractions. Their
contributions are tiny for charmed hadrons but important for bottom hadrons. In particular,
at $\mu=m_b$ these penguin-like terms are nearly five times larger than the current--current NLO
correction to a strange-spectator coefficient and reverse the sign of the total NLO shift. With the
vacuum-insertion matrix elements of the current heavy-quark expansion predictions, the NLO dimension-seven correction changes
$\tau(B^+)/\tau(B_d)$ by $-1.04\%$, three times its experimental error, and $\tau(B_s)/\tau(B_d)$ by
$+0.064\%$, against $-0.0007\%$ at leading order.
The updated ratios lie $0.8\sigma$ below and $1.3\sigma$ above the measurements, and their
uncertainties are dominated by theory. For the bottom baryons, the ratio
$[\Gamma(\Xi_b^0)-\Gamma(\Xi_b^-)]/[\Gamma(\Lambda_b)-\Gamma(\Xi_b^-)]$, with $\Xi_b\to\Lambda_b\pi$ removed from the $\Xi_b$ widths,
is {$0.99\pm0.02$}, with the matrix-element uncertainties mostly cancelled. The measured
	lifetimes give $0.91\pm0.16$. 
At NLO the scale dependence of the nonleptonic dimension-seven term drops by a factor of about two for $B^+$ and four to seventeen for the bottom baryons.}
\begin{document}
\maketitle
\setlength{\abovedisplayskip}{6pt plus 2pt minus 1pt}
\setlength{\belowdisplayskip}{6pt plus 2pt minus 1pt}

\section{Introduction}
\label{sec:introduction}

\begin{figure}[!htbp]
\centering
\includegraphics{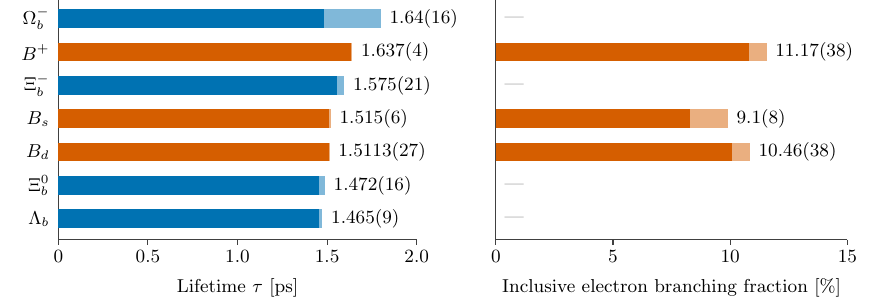}
\caption{Measured lifetimes 
	and inclusive electron fractions 
	of the bottom mesons (orange) and baryons
(blue)~\cite{ParticleDataGroup:2026,Belle:UrquijoElectron2007,Belle:BsElectron2013}. Pale segments span the uncertainties, statistical and
systematic added in quadrature. The numbers in brackets give the
uncertainty in the last digits; $1.64(16)=1.64\pm0.16$.}
\label{fig:bottom-lifetimes}
\end{figure}

Inclusive widths of heavy hadrons are described by the heavy-quark expansion
(HQE)~\cite{Shifman:1984wx,Shifman:1986mx,Bigi:1992su,Blok:1992hw,Blok:1992he, Lenz:2014jha,Albrecht:2024oyn}. At lowest order in $1/m_b$ the width of a
bottom hadron is that of the free bottom quark~\cite{Egner:2024partonic}, so that all bottom hadrons
would have the same lifetime and the same inclusive electron width. 
Unlike those of the charmed hadrons, which can differ several-fold~\cite{Guberina:1979xw,Bilic:1984nq,Shifman:1984wx,Guberina:1986gd,Gratrex:2022xpm},
the measured lifetimes of bottom hadrons differ by at most $12\%$,
as shown in figure~\ref{fig:bottom-lifetimes}. In the HQE these
differences 
are dominated by 
 the spectator contributions~\cite{Rosner:1996fy,Colangelo:1996ta,Pirjol:1998ur,DiPierro:1999tb}
$\boldsymbol C_6\cdot\langle\boldsymbol Q\rangle_H$, with $\boldsymbol Q$ the
four-quark operators of dimension six, $\boldsymbol C_6$ their
short-distance coefficients and $H$ the hadron to be specified in the next section. They start at $1/m_b^3$ but are enhanced by the
two-body phase space $16\pi^2$~\cite{Neubert:1996we}.  
The expansion in both $1/m_b$ and the strong coupling constant $\alpha_s$
is essential to test the idea of quark-hadron duality~\cite{Shifman:2000jv,Bigi:2001ys,Jubb:2016mvq}, which asserts that the HQE can smooth out the contributions of the resonances.

The lifetime ratios are now measured at the level of a few per mille~\cite{HeavyFlavorAveragingGroupHFLAV:2024ctg},
$\tau(B^+)/\tau(B_d)=1.0832(34)$ and
$\tau(B_s)/\tau(B_d)=1.003(4)$~\cite{ParticleDataGroup:2026}, and for the baryons
$\tau(\Xi_b^0)/\tau(\Lambda_b)=1.004(9)$~\cite{LHCb:Xi0Lifetime2025}.
The HQE prediction $\tau(B^+)/\tau(B_d)=1.081^{+0.014}_{-0.016}$~\cite{Egner:2024lay}
agrees with the measurement, but its uncertainty is four times larger.

The coefficients $\boldsymbol C_6$ are known at
next-to-leading order (NLO)~\cite{Ciuchini:2001vx,Beneke:2002rj,Franco:2002fc},
which contributes $+4.5\%$ and $-0.01\%$ to
$\tau(B^+)/\tau(B_d)$ and $\tau(B_s)/\tau(B_d)$, respectively~\cite{Egner:2024lay},
and for $\tau(B^+)/\tau(B_d)$ at
NNLO, which contributes $-1.7\%$~\cite{Moretti:2026lifetimeRatios}. The dimension-seven four-quark
operators $\boldsymbol P$~\cite{Gabbiani:2003pq,Gabbiani:2004tp} contribute
$\boldsymbol C_7\cdot\langle\boldsymbol P\rangle_H$ at $1/m_b^4$, known
only at leading order (LO)~\cite{Cheng:2018rkz,Lenz:2022rbq,Egner:2024lay,Kirk:2017juj}, at the level of
$-0.7\%$ in $\tau(B^+)/\tau(B_d)$.\footnote{Only central values are quoted. The NNLO shift averages the
$\overline{\rm MS}$ and PS mass schemes of ref.~\cite{Moretti:2026lifetimeRatios}.}

\begin{figure}[p]
\centering
\resizebox{0.92\textwidth}{!}{%
\begin{tikzpicture}[topology,font=\fontsize{14.69}{17.6}\selectfont]
\newcommand{\annlegs}{%
  \draw[heavy] (-62,24) -- (-36,0);
  \draw[heavy] (36,0) -- (62,24);
  \draw[light,fermion] (-36,0) -- (-62,-24);
  \draw[light,fermion] (62,-24) -- (36,0);
  \draw[light,fermion=0.55] (4,0) .. controls (10,21) and (30,21) .. (36,0);
  \draw[light,fermion=0.55] (36,0) .. controls (30,-21) and (10,-21) .. (4,0);
  \node[faheavy,anchor=south] at (-62,26) {$b$};
  \node[faheavy,anchor=south] at (62,26) {$b$};
  \node[anchor=north] at (-62,-26) {$\bar s$};
  \node[anchor=north] at (62,-26) {$\bar s$};
  \node[anchor=south] at (20,16) {$c$};
  \node[anchor=north] at (20,-16) {$\bar c$};}
\newcommand{\cutlines}{%
  \draw[heavy] (-58,24) -- (-30,0);
  \draw[heavy] (30,0) -- (58,24);
  \draw[light,fermion=0.3] (-30,0) .. controls (-15,27) and (15,27) .. (30,0);
  \draw[light,fermion=0.65] (-30,0) -- (30,0);
  \draw[light,fermion=0.54] (30,0) .. controls (15,-27) and (-15,-27) .. (-30,0);
  \weakvertex{-30}{0}\weakvertex{30}{0}
  \node[faheavy,anchor=south] at (-58,26) {$b$};
  \node[faheavy,anchor=south] at (58,26) {$b$};
  \node[anchor=east] at (-17,22) {$c$};
  \node[anchor=north] at (12,-1) {$s$};
  \node[anchor=north] at (0,-23) {$\bar c$};}
\begin{scope}[shift={(0,0)}]
  \spectatorlegs
  \draw[light,fermion=0.54] (-32,0) .. controls (-17,26) and (17,26) .. (32,0);
  \draw[light,fermion=0.54] (32,0) .. controls (17,-26) and (-17,-26) .. (-32,0);
  \node[anchor=south] at (0,23) {$c$};
  \node[anchor=north] at (0,-22) {$\bar c$};
  \penguinvertex{-32}{0}\weakvertex{32}{0}
  \node[panel] at (0,-84) {(a) Tree penguin};
\end{scope}
\begin{scope}[shift={(147,0)}]
 \draw[faheavy,line width=1.6bp,fermion] (-50.33,19.94) -- (-21.84,0);
 \draw[faheavy,line width=1.6bp,fermion] (21.84,0) -- (50.33,19.94);
 \draw[line width=0.65bp,fermion=0.5] (-21.84,0) .. controls (-11.40,20.89) and (11.40,20.89) .. (21.84,0);
 \draw[line width=0.65bp,fermion] (50.33,-19.94) -- (21.84,0);
 \draw[line width=0.65bp,fermion=0.45] (21.84,0) .. controls (10,-24) and (-4,-31) .. (-21.84,-31)
   -- (-50.33,-31);
 \draw[line width=0.65bp,fermion=0.3] (-21.84,0) arc[start angle=90,end angle=-270,radius=8];
 \draw[fagluon,line width=0.65bp,decorate,
   decoration={coil,amplitude=2.2bp,segment length=3.2bp,aspect=0.5}] (-21.84,-16) -- (-21.84,-31);
 \fill[fagluon] (-21.84,-16) circle (1.41bp) (-21.84,-31) circle (1.41bp);
 \node[fagluon,anchor=west] at (-18.5,-23.5) {$g$};
 \weakvertex{-21.84}{0}\weakvertex{21.84}{0}
  \node[faheavy,anchor=south] at (-50.33,25) {$b$};
  \node[faheavy,anchor=south] at (50.33,25) {$b$};
  \node[anchor=north] at (-50.33,-35) {$\bar u$};
  \node[anchor=north] at (50.33,-25) {$\bar u$};
  \node[anchor=south] at (0,19) {$s$};
  \node[anchor=west] at (-10,-9) {$c$};
  \node[panel] at (0,-84) {(b) Weak eye,\\ spectator line};
\end{scope}
\begin{scope}[shift={(294,0)}]
  \annlegs
  \draw[light,fermion=0.3] (-36,0) arc[start angle=180,end angle=-180,radius=8];
  \draw[gluon] (-20,0) -- (4,0);
  \strongvertex{-20}{0}\strongvertex{4}{0}\weakvertex{-36}{0}\weakvertex{36}{0}
  \node[anchor=south] at (-28,8) {$c$};
  \node[fagluon,anchor=north] at (-8,-4) {$g$};
  \node[panel] at (0,-84) {(c) Weak eye,\\ pair};
\end{scope}
\begin{scope}[shift={(441,0)}]
 \draw[faheavy,line width=1.6bp,fermion] (-50.33,19.94) -- (-21.84,0);
 \draw[faheavy,line width=1.6bp,fermion] (21.84,0) -- (50.33,19.94);
 \draw[line width=0.65bp,fermion=0.5] (-21.84,0) .. controls (-11.40,20.89) and (11.40,20.89) .. (21.84,0);
 \draw[line width=0.65bp,fermion] (50.33,-19.94) -- (21.84,0);
 \draw[line width=0.65bp,fermion=0.45] (21.84,0) .. controls (10,-24) and (-4,-31) .. (-21.84,-31)
   -- (-50.33,-31);
 \draw[gluon] (-21.84,0) -- (-21.84,-31);
 \strongvertex{-21.84}{-31}
 \node[fagluon,anchor=west] at (-18.5,-16) {$g$};
 \penguinvertex{-21.84}{0}\weakvertex{21.84}{0}
  \node[faheavy,anchor=south] at (-50.33,25) {$b$};
  \node[faheavy,anchor=south] at (50.33,25) {$b$};
  \node[anchor=north] at (-50.33,-35) {$\bar u$};
  \node[anchor=north] at (50.33,-25) {$\bar u$};
  \node[anchor=south] at (0,19) {$s$};
  \node[panel] at (0,-84) {(d) Dipole,\\ spectator line};
\end{scope}
\begin{scope}[shift={(0,-190)}]
  \annlegs
  \draw[gluon] (-36,0) -- (4,0);
  \strongvertex{4}{0}\penguinvertex{-36}{0}\weakvertex{36}{0}
  \node[fagluon,anchor=north] at (-14,-4) {$g$};
  \node[panel] at (0,-84) {(e) Dipole,\\ pair};
\end{scope}
\begin{scope}[shift={(147,-190)}]
  \cutlines
  \draw[gluon] (0,20.25) -- (0,50);
  \strongvertex{0}{20.25}\bgfield{0}{50}
  \node[fagluon,anchor=west] at (5,40) {$g$};
  \node[panel] at (0,-84) {(f) One gluon};
\end{scope}
\begin{scope}[shift={(294,-190)}]
  \cutlines
  \draw[gluon] (0,20.25) -- (0,54);
  \draw[light,fermion] (-40,54) -- (0,54);
  \draw[light,fermion] (0,54) -- (40,54);
  \strongvertex{0}{20.25}\strongvertex{0}{54}
  \node[anchor=east] at (-42,54) {$f$};
  \node[anchor=west] at (42,54) {$f$};
  \node[fagluon,anchor=west] at (5,38) {$g$};
  \node[panel] at (0,-84) {(g) Gluon on $f$};
\end{scope}
\begin{scope}[shift={(441,-190)}]
  \cutlines
  \draw[gluon] (0,20.25) -- (0,50);
  \draw[gluon] (10,-18.5) -- (10,-50);
  \strongvertex{0}{20.25}\strongvertex{10}{-18.5}\bgfield{0}{50}\bgfield{10}{-50}
  \node[fagluon,anchor=west] at (5,40) {$g$};
  \node[fagluon,anchor=west] at (15,-42) {$g$};
  \node[panel] at (0,-84) {(h) Two gluons};
\end{scope}
\path[use as bounding box] (-67.47,-292) rectangle (508.47,84);
\end{tikzpicture}%
}
\caption{{Forward graphs of the weak Hamiltonian. Penguin-like terms: (a) the tree penguin, the weak-vertex eye
with its gluon (b) on the spectator line or (c) producing a quark pair, and the chromomagnetic dipole with its
gluon (d) on the spectator line or (e) producing a quark pair. Gluon emission: (f) one background gluon, (g) one
gluon ending on a light-quark line $f$, and (h) two background gluons. Crosses mark background gluons. Thick
lines denote bottom quarks, squares current--current, diamonds penguin, and dots QCD vertices.}}
\label{fig:penguin-topologies}

\vspace{5mm}

\centering
\resizebox{0.92\textwidth}{!}{%
\begin{tikzpicture}[topology,font=\fontsize{14.69}{17.6}\selectfont]
\newcommand{\eyelegs}{%
  \draw[heavy] (-56,-24) -- (0,0);
  \draw[heavy] (0,0) -- (56,-24);
  \node[faheavy,anchor=north] at (-56,-26) {$b$};
  \node[faheavy,anchor=north] at (56,-26) {$b$};}
\newcommand{\eyeloop}{%
  \draw[light,fermion=0.3] (0,0) .. controls (-28,6) and (-22,42) .. (0,42)
    .. controls (22,42) and (28,6) .. (0,0);
  \node[anchor=east] at (-21,24) {$q$};}
\newcommand{\spectatorvertex}{\fill[faspectator] (0,0) circle (4.48bp);}
\begin{scope}[shift={(0,0)}]
  \eyelegs\eyeloop
  \draw[gluon] (0,42) -- (0,72);
  \strongvertex{0}{42}\spectatorvertex\bgfield{0}{72}
  \node[fagluon,anchor=west] at (5,64) {$g$};
  \node[panel] at (0,-68) {(a) One gluon};
\end{scope}
\begin{scope}[shift={(147,0)}]
  \eyelegs\eyeloop
  \draw[gluon] (0,42) -- (0,72);
  \draw[light,fermion] (-44,72) -- (0,72);
  \draw[light,fermion] (0,72) -- (44,72);
  \strongvertex{0}{42}\strongvertex{0}{72}\spectatorvertex
  \node[anchor=east] at (-46,72) {$f$};
  \node[anchor=west] at (46,72) {$f$};
  \node[fagluon,anchor=west] at (5,57) {$g$};
  \node[panel] at (0,-68) {(b) Gluon on $f$};
\end{scope}
\begin{scope}[shift={(147,-168)}]
  \eyelegs
  \draw[gluon] (0,4.5) -- (0,52);
  \sourcevertex{0}{0}\bgfield{0}{52}
  \node[fagluon,anchor=west] at (5,44) {$g$};
  \node[panel] at (0,-68) {(e) $P_D$ insertion};
\end{scope}
\begin{scope}[shift={(294,0)}]
  \eyelegs\eyeloop
  \draw[gluon] (-14,37) -- (-30,66);
  \draw[gluon] (14,37) -- (30,66);
  \strongvertex{-14}{37}\strongvertex{14}{37}\spectatorvertex\bgfield{-30}{66}\bgfield{30}{66}
  \node[fagluon,anchor=east] at (-24,50) {$g$};
  \node[fagluon,anchor=west] at (24,50) {$g$};
  \node[panel] at (0,-68) {(c) Loop emission};
\end{scope}
\begin{scope}[shift={(441,0)}]
  \eyelegs\eyeloop
  \draw[gluon] (0,42) -- (0,72);
  \draw[gluon] (0,0) -- (0,-30);
  \strongvertex{0}{42}\spectatorvertex\bgfield{0}{72}\bgfield{0}{-30}
  \node[fagluon,anchor=west] at (5,64) {$g$};
  \node[fagluon,anchor=west] at (4,-24) {$g$};
  \node[panel] at (0,-68) {(d) Vertex emission};
\end{scope}
\begin{scope}[shift={(294,-168)}]
  \eyelegs
  \draw[gluon] (-3.2,3.2) -- (-26,48);
  \draw[gluon] (3.2,3.2) -- (26,48);
  \sourcevertex{0}{0}\bgfield{-26}{48}\bgfield{26}{48}
  \node[fagluon,anchor=east] at (-24,22) {$g$};
  \node[fagluon,anchor=west] at (24,22) {$g$};
  \node[panel] at (0,-68) {(f) $\boldsymbol R_{GG}$ insertion};
\end{scope}
\path[use as bounding box] (-67.47,-248) rectangle (508.47,84);
\end{tikzpicture}%
}
\caption{{Eyes of a spectator operator (filled circle) in the effective theory, with (a) one background gluon,
(b) one gluon ending on a light-quark line $f$, and two background gluons, (c) both from the loop or (d) one
from the covariant derivatives of the vertex, shown for $P_{1,2}^{q,1/8}$. They reproduce the infrared
logarithms of figures~\ref{fig:penguin-topologies}f--h. The tree insertions of (e) $P_D$ and (f) $\boldsymbol R_{GG}$
(open circle) carry the coefficients $C_\sigma$ and $\boldsymbol C_{GG}$. Crosses mark background gluons, and thick lines
are bottom quarks.}}
\label{fig:eyes}
\end{figure}

In our previous work~\cite{Liu:charmDim7}, we computed the NLO correction to the connected
current--current part of $\boldsymbol C_7$ for charm. With $c\to b$ in the heavy
fields the same coefficients complete the NLO result for $b\to c\bar ud$. For $b\to c\bar cs$, the $c\bar c$ eye
contraction and the penguin operators are also needed (figure~\ref{fig:penguin-topologies}). Both are suppressed in the
charm counterparts $c\to s\bar su$ and $c\to d\bar du$, whose contributions
cancel by the GIM mechanism. In bottom, 
the penguin operators carry $V_{tb}V_{ts}^*$, of the same size as the tree-level $V_{cb}V^*_{cs}$, and are of the same order as the NLO connected current--current part. A light-quark
line of a spectator operator can also close into a loop that emits a gluon, as depicted in {figure~\ref{fig:eyes}a}.
These spectator-operator eyes, also omitted in charm, are matrix elements of
two-quark operators. They are not enhanced by $16\pi^2$~\cite{Lenz:2020oce,King:2021xqp,Mohamed:2026thesis} but play a role in the evolution of the matrix elements.

In this paper we complete the NLO dimension-seven coefficients for bottom
decay. Section~\ref{sec:operators} outlines the calculation,
section~\ref{sec:coefficients} gives the four-quark and two-quark coefficients and
the leading anomalous dimensions, section~\ref{sec:lifetime-differences} the changes in
the meson and baryon lifetime ratios
with the vacuum-insertion approximation~(VIA) and the homogeneous bag model, respectively.
We conclude in section~\ref{sec:conclusions}.
The ancillary files give the coefficients with a usage
notebook.\footnote{ChatGPT Astra~6.2, Claude
	Opus~5.5 and Claude Fable~5.2 were used to generate the ancillary
	codes and to double-check the results. 
} 

\section{Outline of the NLO calculation}
\label{sec:operators}

For $b\to c \bar u d/s$, there are no penguin operators, and the forward amplitudes are calculated as in our previous work~\cite{Liu:charmDim7}.
For $b\to c\bar cs$ the nonleptonic weak Hamiltonian is
\begin{equation}
 {\cal H}_{\mathrm{eff}}^{b\to c\bar cs}=\frac{G_F}{\sqrt{2}}\biggl[V_{cb}V_{cs}^*(c_1 W_1^{ccs}+c_2 W_2^{ccs})
  -V_{tb}V_{ts}^*\biggl(\sum_{j=3}^{6} c_j W_j^{s}+c_{8G} W_{8G}^{s}\biggr)\biggr]+\mathrm{h.c}.
 \label{operators:hamiltonian}
\end{equation}
The channel $b\to c\bar cd$ is obtained by the trivial replacement $s \to d$. We use the effective Hamiltonian and the operator numbering of
ref.~\cite{Buchalla:1995vs}, in which $W_2^{ccs}$ is the colour-singlet operator and $|c_2|>|c_1|$.
We write $M=m_b^{\rm pole}$. The chromomagnetic operator is
\begin{equation}
 W_{8G}^{s}=\frac{g_s}{8\pi^2}\,
 (\bar s\sigma^{\mu\nu}[M(1+\gamma_5)+m_s(1-\gamma_5)]t^A b)G^A_{\mu\nu}.
 \label{operators:penguins}
\end{equation}
Its $m_s$ term carries the same coefficient $c_{8G}$ and contributes at first
order in the light-quark mass. We use $D_\mu=\partial_\mu-ig_s t^AA_\mu^A$, $\Tr(t^At^B)=\delta^{AB}/2$ and
$\sigma^{\mu\nu}=i[\gamma^\mu,\gamma^\nu]/2$. In the counting of ref.~\cite{Buchalla:1995vs},
$c_{1,2}=O(1)$, $c_{3,\ldots,6}=O(\as)$ and $c_{8G}^{(0)}=O(1)$, with $\as=\alpha_s(\mu)/(4\pi)$.
We work in pure QCD up to the order of $a_s$.
At NLO we retain the interference of $W_{1,2}$ with a tree insertion of $W_{3,\ldots,6, 8 G}$, whereas the products of penguin operators are dropped.
For a retained $u$ the gluon of $W_{8G}$ can also attach to the spectator line, as in {figure~\ref{fig:penguin-topologies}d}. There the gluon and the two intermediate quarks can be on shell at the same time. After the expansion in the spectator momentum the gluon and light-quark propagators share the pole at $g^2=0$, and their product is treated with $\delta'(g^2)$ and its higher derivatives, as in appendix~A.4 of our previous work~\cite{Liu:charmDim7} and in refs.~\cite{Blok:1993va,Manohar:1993qn}.
At this order the mass scheme of eq.~\eqref{operators:penguins} does not matter.

For a bottom hadron $H$ of mass $M_H$ we write $\langle O\rangle_H=\langle H|O|H\rangle/(2M_H)$.
Brackets without a subscript $H$ denote partonic matrix elements. Superscripts $(0)$ and $(1)$
on a matrix element denote tree level and the coefficient of $\as$, respectively.
For instance $c_i = c_i^{(0)} +\as c_i ^{(1)} + O (\as^2)$. 
With the two-quark terms of the vector Darwin operator $Q_D$ and the spin Darwin operator
$P_D$, the spectator contribution to the width is
\begin{eqnarray}
 \Gamma_{\rm spec}(H) &=& \frac{G_F^2|V_{cb}|^2M^2}{6\pi}\biggl[\sum_{q=u,d,s}\bigl(\boldsymbol C_6^q\cdot\langle\boldsymbol Q^q\rangle_H
      +\boldsymbol C_7^q\cdot\langle\boldsymbol P^q\rangle_H\bigr) \nonumber \\
  && {}-\frac{C_D\langle Q_D\rangle_H+C_\sigma\langle P_D\rangle_H}{16\pi^2}{}+\frac{\boldsymbol C_{GG}\cdot\boldsymbol r_{GG}(H)}{32\pi^2M}\biggr], \label{eq:width}
\end{eqnarray}
with $\boldsymbol Q^q=(Q^q,Q_S^q,T^q,T_S^q)$ and
$\boldsymbol P^q=(P_1^{q,1},\ldots,P_5^{q,1},P_1^{q,8},\ldots,P_5^{q,8})$.
The last term contains the two-quark operators with two field strengths through the six
parameters $\boldsymbol r_{GG}  $~\cite{Mohamed:2026thesis}.
At the matching scale $\mu=M$ we integrate out charm, treated as hard, and the bottom quark
except for a static valence field, whose $b$ and $\bar b$ annihilate the initial and final bottom quark,
respectively. 
With ${\rm L,R}=1\mp\gamma_5$ the dimension-six four-quark operators are
\begin{equation}
 \begin{aligned}
  Q^q &= (\bar b\gamma_\mu{\rm L}q)(\bar q\gamma^\mu{\rm L}b), &
  Q_S^q &= (\bar b{\rm L}q)(\bar q{\rm R}b), \\
  T^q &= (\bar b\gamma_\mu{\rm L}\,t^Aq)(\bar q\gamma^\mu{\rm L}\,t^Ab), &
  T_S^q &= (\bar b{\rm L}\,t^Aq)(\bar q{\rm R}\,t^Ab).
 \end{aligned}
 \label{operators:dimension-six}
\end{equation}
In the field order
$(\bar b_i,q_j,\bar q_k,b_l)$ the colour tensors are
${\cal C}^1_{ij;kl}=\delta_{ij}\delta_{kl}$ and
${\cal C}^8_{ij;kl}=t^A_{ij}t^A_{kl}$.

For ${\rm c}=1,8$ and $m_q=\overline m_q(\mu)$, the dimension-seven four-quark operators are
\begin{equation}
 \begin{aligned}
  P_1^{q,{\rm c}} &= \frac{1}{2M^2}\bigl[{\cal C}^{\rm c}_{ij;kl}
       ((\bar b\overleftarrow D_\rho)_i\gamma_\mu{\rm L}(D^\rho q)_j)
       (\bar q_k\gamma^\mu{\rm L}b_l)+\mathrm{h.c.}\bigr], \\
  P_2^{q,{\rm c}} &= -\frac{1}{M^2}\bigl[{\cal C}^{\rm c}_{ij;kl}
       ((\bar b\overleftarrow D_\rho)_i{\rm L}(D^\rho q)_j)
       (\bar q_k{\rm R}b_l)+\mathrm{h.c.}\bigr], \\
  P_3^{q,{\rm c}} &= \frac{m_q}{M}\,{\cal C}^{\rm c}_{ij;kl}\bigl[(\bar b_i{\rm L}q_j)(\bar q_k{\rm L}b_l)
       +(\bar b_i{\rm R}q_j)(\bar q_k{\rm R}b_l)\bigr], \\
  P_4^{q,{\rm c}} &= \frac{m_q}{M}\,{\cal C}^{\rm c}_{ij;kl}\bigl[(\bar b_i{\rm L}b_l)(\bar q_k{\rm L}q_j)
       +(\bar b_i{\rm R}b_l)(\bar q_k{\rm R}q_j)\bigr], \\
  P_5^{q,{\rm c}} &= \frac{{\cal C}^{\rm c}_{il;kj}}{M}\bigl[(\bar b\overleftarrow D_\mu)_i\sigma^{\mu\nu}b_l
       +\bar b_i\sigma^{\mu\nu}(D_\mu b)_l\bigr](\bar q_k\gamma_\nu{\rm L}q_j),
 \end{aligned}
 \label{operators:dimension-seven}
\end{equation}
and the two-quark operators of eq.~\eqref{eq:width} are
\begin{eqnarray}
 Q_D &=& g_s\bar b\gamma^\nu[D^\mu,G_{\mu\nu}]b, \label{darwin:two-quark}   ~~~
 P_D =  -\frac{g_s}{M}\bar b\sigma^{\mu\nu}[D_\mu,[D^\alpha,G_{\alpha\nu}]]b .   
\end{eqnarray}
\looseness=-1
The labels $Q_D$ and $P_D$ follow the spectator convention for dimensions six and seven,
counting the dimension of $P_D$ before its explicit $1/M$.  
We keep $z = (m_c^{\rm pole}/M)^2$ to all orders in ${\bf C}$ but retain only the first order in $m_s/M$.

For a spectator-operator eye the slopes of the heavy-quark Dirac and Pauli
form factors select the two-quark operators $Q_D$ and $P_D$ of eq.~\eqref{darwin:two-quark}. With
$G_{\mu\nu}=(i/g_s)[D_\mu,D_\nu]$ the gluon equation of motion (EOM) reads
\begin{equation}
 [D^\mu,G_{\mu\nu}]=-g_s\,t^A\sum_f\bar f\gamma_\nu t^Af, \label{darwin:gluon-eom}
\end{equation}
where $f$ runs over the active flavours $u$, $d$ and $s$. The EOM~\cite{Mannel:2020fts} gives the following relations
for parity-even forward matrix elements
\begin{eqnarray}
 \langle Q_D\rangle_H  
 &=& g_s^2\sum_f\Bigl(-\frac29\langle Q^f\rangle_H+\frac49\langle Q_S^f\rangle_H
 +\frac16\langle T^f\rangle_H-\frac13\langle T_S^f\rangle_H\Bigr), \label{darwin:eom} \\
 \langle P_D\rangle_H &=& -g_s^2\sum_f \langle P_5^{f,8}\rangle_H. \nonumber
\end{eqnarray}
The parity-odd parts of the matrix elements are dropped.

In the reparametrization-invariant convention~\cite{Mannel:2018mqv,Mannel:2023yqf}, the Darwin
parameter is $\rho_D(H)=\langle\bar b[D_\mu,[D^2,D^\mu]]b\rangle_H/(4M)$, and the two-quark operators with two
field strengths are
\begin{eqnarray}
 R_G &=& \frac1M\bar b[D_\mu,D_\nu][D^\mu,D^\nu]b,\qquad
 S_B=\frac1M\bar b[D_\mu,D_\alpha][D^\mu,D_\beta](-i\sigma^{\alpha\beta})b, \label{darwin:rpi-definitions} \\
 R_E &=& \frac1M\bar b[v\cdot D,D_\mu][v\cdot D,D^\mu]b,\qquad
 S_E=\frac1M\bar b[v\cdot D,D_\alpha][v\cdot D,D_\beta](-i\sigma^{\alpha\beta})b, \nonumber \\
 R_G^{(1)} &=& \frac{g_s^2}{M}\,\bar bb\,G^A_{\mu\nu}G^{A\mu\nu},\qquad
 R_E^{(1)}=\frac{g_s^2}{M}\,\bar bb\,v^\alpha v^\beta G^A_{\alpha\nu}G^{A}{}_\beta{}^\nu, \nonumber
\end{eqnarray}
where $v$ is the hadron velocity. We write $\boldsymbol R_{GG}=(R_E,R_G,S_E,S_B,R_E^{(1)},R_G^{(1)})$ and
$\boldsymbol r_{GG}(H)=M\langle\boldsymbol R_{GG}\rangle_H=(r_E,r_G,s_E,s_B,r_E^{(1)},r_G^{(1)})$, of mass dimension
four.

In forward matrix elements the Jacobi identity and the heavy-quark EOM give
\begin{equation}
 \langle Q_D\rangle_H=2\rho_D+\frac{r_G}{M}-\frac12\langle P_D\rangle_H,\qquad
 \langle P_D\rangle_H=\frac{s_{qB}-4s_B}{2M}, \label{darwin:matrix-elements}
\end{equation}
with the spin parameter $s_{qB}$ of refs.~\cite{Mannel:2023yqf,Mohamed:2026thesis}. The usual parameters thus
mix the two classes: $\rho_D$ differs from $\langle Q_D\rangle_H/2$ by the dimension-seven terms $r_G$ and
$\langle P_D\rangle_H$, and $s_{qB}$ mixes $P_D$ with $s_B$. We therefore use $Q_D$ and $P_D$, which are four-quark
operators by eq.~\eqref{darwin:eom}, and keep the two-field-strength operators $\boldsymbol R_{GG}$ separate.

As in our previous work, the forward amplitude ${\cal A}_d$ in $d$ dimensions is matched onto
\begin{equation}
 {\cal A}_d={\bf C}\langle\boldsymbol O\rangle+{\bf C}_E\langle{\bf E}\rangle,
 \label{scheme:matching}
\end{equation}
where $\boldsymbol O$ collects the physical operators of
eq.~\eqref{eq:width}, and the evanescent operators ${\bf E}$ collect the Dirac structures that vanish at $d=4$ at LO.
With the static valence field, $\langle\boldsymbol O\rangle$ contains no contraction of the
bottom fields within one operator, which would give local operators without bottom fields.
With every term expanded in $\as$ like the matrix elements, eq.~\eqref{scheme:matching} reads at $O(\as)$
\begin{equation}
 {\cal A}_d^{(1)}={\bf C}^{(1)}\langle\boldsymbol O\rangle^{(0)}+{\bf C}^{(0)}\langle\boldsymbol O\rangle^{(1)}
 +{\bf C}_E^{(0)}\langle{\bf E}\rangle^{(1)}+{\bf C}_E^{(1)}\langle{\bf E}\rangle^{(0)}.
 \label{scheme:matching-as}
\end{equation}
As in our previous work, we drop the $1/\eps_{\rm IR}$ terms, which are the same on both sides.
We use the same finite renormalization of the evanescent operators, which sets the non-IR finite part of
${\bf C}_E^{(0)}\langle{\bf E}\rangle^{(1)}$ to zero. The remaining finite parts fix ${\bf C}^{(1)}$.
The Born amplitude ${\cal A}_d^{(0)}$ contains only $W_{1,2}$ without gluon corrections. Its sources and its evanescent operators ${\bf C}_E^{(0)}{\bf E}$ are
the same as those of our previous work with $c\to b$ in the heavy fields.
The insertions of $W_{3,\ldots,6,8G}$ enter at $O(\as)$ at tree level, where no pole multiplies their
$O(\eps)$ terms.

We use naive dimensional regularization (NDR) with an anticommuting $\gamma_5$ and $\MSb$ subtraction.
A $d$-dimensional Dirac structure that multiplies a UV or IR pole is written as four-dimensional ones with
the Hermitian-averaged Greek projection
\begin{equation}
 \Pi_H(O)=\frac12\Bigl[\Pi(O)+\bigl(\Pi(O^\dagger)\bigr)^\dagger\Bigr],
 \label{scheme:greek}
\end{equation}
where $\Pi$ is the NDR Greek projection~\cite{Tracas:1982gp} and the remainder is evanescent. The average
makes the result Hermitian. With each $P_i$ we also insert its Fierz form $\mathcal F[P_i]$ and fix the
$O(\eps)$ freedom of their evanescent operators~\cite{Herrlich:1994kh} by
\begin{equation}
 \langle P_i-\mathcal F[P_i]\rangle^{(1)}_{\rm fin}=0,
 \label{scheme:fierz}
\end{equation}
together with the vanishing of the $\Pi_H$ image of their summed evanescent trees.
In an eye we always place the light quark and antiquark in different bilinears, through $\mathcal F$ where
needed. Then $\langle P_i\rangle_{\rm eye}=\langle\mathcal F[P_i]\rangle_{\rm eye}$ holds before any finite subtraction, and
eq.~\eqref{scheme:fierz} is automatic for the eyes.

\begin{table}[!t]
\centering\small
\setlength{\tabcolsep}{5pt}
\begin{tabular}{lcccc}
\toprule
 & \multicolumn{2}{c}{One gluon, $(Q_D,P_D)/g_s^2$} & \multicolumn{2}{c}{Two gluons, $\boldsymbol R_{GG}/g_s^2$} \\
\cmidrule(lr){2-3}\cmidrule(lr){4-5}
Insertion & $\gamma^{(0)}$ & $J$ & $\gamma^{(0)}$ & $J$ \\
\midrule
$Q^q$ & $(-8,0)/3$ & $(-4,0)/3$ & $0$ & $0$ \\
$Q_S^q$ & $(4,0)/3$ & $0$ & $0$ & $0$ \\
$T^q$ & $(4,0)/9$ & $(2,0)/9$ & $0$ & $0$ \\
$T_S^q$ & $(-2,0)/9$ & $0$ & $0$ & $0$ \\
\midrule
$P_1^{q,1}$ & $(0,2)/3$ & $(0,-1)/3$ & $(-8,2,4,-2,0,0)/3$ & $(-4,1,-2,1,0,0)/3$ \\
$P_2^{q,1}$ & $(0,-2)/3$ & $0$ & $(-8,2,-4,2,0,0)/3$ & $0$ \\
$P_3^{q,1}$ & $0$ & $(0,2)/3$ & $0$ & $(0,-2,0,-2,0,0)/3$ \\
$P_4^{q,1}$ & $0$ & $0$ & $0$ & $(0,4,0,0,0,0)/3$ \\
$P_5^{q,1}$ & $0$ & $0$ & $0$ & $0$ \\
\midrule
$P_1^{q,8}$ & $(0,-1)/9$ & $(0,1)/18$ & $(8,-2,-4,2,12,-3)/18$ & $(8,-2,4,-2,12,-3)/36$ \\
$P_2^{q,8}$ & $(0,1)/9$ & $0$ & $(8,-2,4,-2,12,-3)/18$ & $0$ \\
$P_3^{q,8}$ & $0$ & $(0,-1)/9$ & $0$ & $(0,2,0,2,0,3)/18$ \\
$P_4^{q,8}$ & $0$ & $0$ & $0$ & $(0,-2,0,0,0,-3)/9$ \\
$P_5^{q,8}$ & $(0,-4)/3$ & $(0,-1)/3$ & $0$ & $0$ \\
\bottomrule
\end{tabular}
\caption{Eyes per loop flavour, given by $\gamma^{(0)}_{OO'}$ and $J_{OO'}$ of eq.~\eqref{darwin:eye-massive} as
vectors over $(Q_D,P_D)/g_s^2$ and over $\boldsymbol R_{GG}/g_s^2=(R_E,R_G,S_E,S_B,R_E^{(1)},R_G^{(1)})/g_s^2$,
with terms of order $m_q^2$ dropped.}
\label{darwin:eyes}
\end{table}
We take every eye as an open Dirac chain in $4-2\eps$ dimensions. For instance, we have that
\begin{eqnarray}
 \langle W_2^{ccs}\rangle^{(1)}_{\rm eye} &=& \frac{\mathcal E_c(g^2)}4
  \Biggl[\langle W_4^{s}\rangle^{(0)}+\langle W_6^{s}\rangle^{(0)}
  -\frac{\langle W_3^{s}\rangle^{(0)}+\langle W_5^{s}\rangle^{(0)}}{3}\Biggr], \nonumber \\
 \mathcal E_r(g^2) &=& \frac43+8\int_0^1 dx\,x(1-x)
      \log\frac{m_r^2-x(1-x)g^2-i0}{\mu^2}, \label{operators:eye}
\end{eqnarray}
where eye in the subscript stands for $c \bar c $ in $W_2^{ccs}$ annihilating into a gluon~\cite{Buchalla:1995vs}, as in {figures~\ref{fig:penguin-topologies}b and~c},
and $\mathcal E_r$ is the loop function of a quark $r$ of mass $m_r$ at gluon virtuality $g^2$.   
On the other hand, the $W_1^{ccs}$ eye vanishes by the colour trace.

The penguin contractions add the eyes of the spectator operators, in which the light quark and antiquark of
$O^q$ close into a loop that emits a gluon ({figures~\ref{fig:eyes}a and~b}). In $P_{4,5}$ we therefore use
$\mathcal F[P_{4,5}]$. Hereafter, we keep the Dirac and Pauli form factors of the eye to second order in the gluon
momentum, since higher orders give
operators beyond dimension seven. For a loop of mass $m_q$ it reads
\begin{equation}
 \langle O^q\rangle^{(1)}_{\rm eye}=\sum_{O'}\Bigl[J_{OO'}-\frac{\gamma^{(0)}_{OO'}}{2}\Bigl(\frac1{\eps_{\rm UV}}
 +\log\frac{\mu^2}{m_q^2}\Bigr)\Bigr]\langle O'\rangle^{(0)}, \label{darwin:eye-massive}
\end{equation}
where $\gamma^{(0)}_{OO'}$ and $J_{OO'}$ are the entries of $\boldsymbol\gamma^{(0)}$ and ${\bf J}$ for the
mixing of $O^q$ into $O'$, listed in table~\ref{darwin:eyes}. The light-quark mass enters only through the
logarithm, and we drop terms of order $m_q^2$. The eye depends only on the scale $m_q$ and has no infrared divergence, so the logarithm carries the coefficient of the UV pole, which does not hold for the infrared-divergent connected gluon exchanges of our previous work~\cite{Liu:charmDim7}. With one gluon $O'$ is $Q_D/g_s^2$~\cite{Mannel:2020fts,Moreno:2024darwin} or
$P_D/g_s^2$. With two gluons, from the loop or from the covariant derivatives of $P_{1,2}$
({figures~\ref{fig:eyes}c and~d}), it runs over the six operators $\boldsymbol R_{GG}/g_s^2$. The two-gluon eyes of $Q^q,Q_S^q,T^q,T_S^q$ have no
term of this form for any $m_q$, since the loop gives no $1/M$. The two-gluon eyes of
$P_5^{q,1/8}$ belong to the covariant $P_D$. The $P_{3,4}^{q,1/8}$ eyes give no UV pole in the
projections of table~\ref{darwin:eyes} at the retained order in the light-quark mass.  The other contractions of $\langle O^q\rangle^{(1)}$, with their poles and finite parts,
are given in our previous work. The eyes give no finite mixing of dimension-seven operators into dimension-six ones, so the
finite seven-to-six subtraction ${\bf F}_{76}$ of our previous work is unchanged. In addition, a one-gluon eye leaves no evanescent remainder, so the penguin contributions add no evanescent
operator at one gluon. With two gluons the pole of the $P_2$ eye also
contains $\slashed v\gamma^{[\mu\nu\rho\sigma]}G_{\mu\nu}G_{\rho\sigma}$ with all indices transverse to $v$, which
vanishes in four dimensions. The projection $\Pi_H$ drops this evanescent term.

{For the two-quark coefficients the outgoing gluons are off-shell background fields, expanded to second order in
their momenta. An on-shell gluon has $k^2=k\cdot\varepsilon=0$, so $[D^\mu,G_{\mu\nu}]$ and with it the tree matrix
elements of $Q_D$ and $P_D$ vanish. With background fields no graph with a three-gluon vertex is needed, and the
commutator terms of the two-gluon eyes of $P_5^{q,1/8}$ complete the covariant $P_D$. For the four-quark
coefficients the external quarks are on shell, and a gluon that ends on a light-quark line $f$ is internal. Its
propagator cancels against the factor $k^2$ of the expanded eye. Through eq.~\eqref{darwin:eom},
figures~\ref{fig:penguin-topologies}g and~\ref{fig:eyes}b therefore give the same coefficient as
figures~\ref{fig:penguin-topologies}f and~\ref{fig:eyes}a, written as a shift of $C_{P_5^{f,8}}$ for each light
flavour $f$.}

{All infrared singularities of figures~\ref{fig:penguin-topologies} and~\ref{fig:eyes} come from massless quarks
and are regulated by the light-quark masses. The $1/\eps_{\rm IR}$ poles dropped above arise only in the connected
gluon exchanges of our previous work~\cite{Liu:charmDim7}. We use the light-quark masses as regulators, not
$1/\eps_{\rm IR}$, for two reasons. A light-quark loop then has the same formula as a charm loop with $m_c\to m_q$,
and the strange mass is kept anyway at first order in $P_{3,4}$. In figures~\ref{fig:penguin-topologies}f--h a light line of the cut can become soft. In this region the other
lines shrink to the LO four-quark vertex and the soft line closes into the loop of figure~\ref{fig:eyes}. The
logarithms $\log z_q$, $z_q=m_q^2/M^2$, of figures~\ref{fig:penguin-topologies}f, g and~h thus cancel against the
$\log(\mu^2/m_q^2)$ of eq.~\eqref{darwin:eye-massive} in figures~\ref{fig:eyes}a, b and~c, d, respectively, and
leave $l=\log z_q+\log(\mu^2/m_q^2)$ in $C_D$, $C_\sigma$ and $\boldsymbol C_{GG}$. The gluon of the eyes in
figure~\ref{fig:eyes} couples to every light flavour alike, so the logarithms they absorb are the same for all
spectator flavours. Figures~\ref{fig:penguin-topologies}a--e fix the spectator flavour at a weak vertex and
therefore cannot be infrared divergent. Figures~\ref{fig:penguin-topologies}a, c and~e, and figure~\ref{fig:penguin-topologies}b
with a charm loop, are finite cut by cut. Single cuts of figures~\ref{fig:penguin-topologies}b with a $u$ loop
and~d are singular at $g^2\to0$, and these singularities cancel in the sum of the cuts. In
figure~\ref{fig:penguin-topologies}d the gluon and light-quark propagators share the pole at $g^2=0$, so only
this sum is computed, through $\delta'(g^2)$. We have checked the cancellation of $\log z_q$ explicitly. In this check
$K_{u,n}^{i,{\rm c}}$ of eq.~\eqref{bottom:eyeumassless} is the limit $z\to0$ of $K_{c,n}^{i,{\rm c}}$, and the
dipole shifts for a retained $u$ contain neither $l$ nor $\log m_u$.}

The Wilson coefficients are given in appendix~\ref{app:coefficients}. 

\section{Wilson coefficients}
\label{sec:coefficients}

\subsection{Four-quark coefficients}
\label{sec:bottom}

The spectator flavour decides which topologies contribute. For $q=u$, the current--current operators
(Tree$^2$) contribute mainly through the Pauli interference of $b\to c\bar ud'$, $d'=d,s$, while the
penguin-like terms can only enter as in {figures~\ref{fig:penguin-topologies}b and~d}, where the gluon attaches to the
spectator line. The Tree$^2$ terms are not CKM suppressed, but the penguin-like ones need $b\to u\bar ud'$ and
are suppressed by $|V_{ub}/V_{cb}|^2$. In $P_1^{u,1}$ the negative $c_1c_2$ term cancels most of the $c_2^2$
term, so its LO value depends strongly on $(c_1,c_2)$ and hence on $\mu$. For $q=d,s$, both enter only through
weak exchange, as in {figures~\ref{fig:penguin-topologies}a, c and~e}. The Tree$^2$ terms come mainly from
$b\to c\bar ud$ and $b\to c\bar cs$. At LO the singlet operators $P_{1}^{q,1}$ carry the colour-suppressed
$(3c_1+c_2)^2$, and $P_2^{q,{\rm c}}$ is helicity suppressed to $O(z^2)$; the gluon emitted at NLO lifts both
suppressions, so there the NLO correction exceeds the LO value. The penguin-like terms are not suppressed for
$q=s$, since $b\to c\bar cs$ carries $V_{cb}V_{cs}^*\simeq-V_{tb}V_{ts}^*$, as for the penguin contributions to the partonic $b\to c\bar cs$ width~\cite{Lenz:1997aa,Krinner:2013cja}. For $q=d$ the leading channel $b\to c\bar ud$ has no penguin, and they come only with the
Cabibbo-suppressed $b\to c\bar cd$  and the $|V_{ub}|$-suppressed $b\to u\bar ud$.

With   the inputs of table~\ref{tab:inputs}, 
table~\ref{bottom:totals} gives the coefficients of $P_{1,\ldots,5}^{q,1/8}$ for each retained flavour,
split into their contributions. As in our previous
work~\cite{Liu:charmDim7}, we expand the current--current weights
$(\omega_{22},\omega_{12},\omega_{11})=(c_2^2,c_1c_2,c_1^2)$ as $\omega_w=\omega_w^{(0)}+\as\omega_w^{(1)}$,
where $\omega_w^{(0)}$ is taken from $(c_1,c_2)_{\rm LO}$ and $\as\omega_w^{(1)}$ is the change to the NLO pair.
The LO and Tree$^2$ NLO rows of table~\ref{bottom:totals} are then $C_{P_i}^{(0)}$ and $\as C_{P_i}^{(1)}$, with
\begin{equation}
 C_{P_i}^{(0)}=\sum_w\omega_w^{(0)}C_{P_i,w}^{(0)},\qquad
 C_{P_i}^{(1)}=\sum_w\bigl[\omega_w^{(1)}C_{P_i,w}^{(0)}+\omega_w^{(0)}C_{P_i,w}^{(1)}\bigr],
 \label{bottom:weak-summed}
\end{equation}
where the product $\as^2\omega_w^{(1)}C_{P_i,w}^{(1)}$ is beyond NLO and dropped. The penguin + eye row is the
sum of the tree penguin and the weak eye, whose scale and scheme dependences cancel against each other. This
row and the dipole row are already of $O(\as)$ and therefore use $(c_1,c_2)_{\rm LO}$. The SL rows, present only
for $q=u$, are the $c\to q\ell^+\nu_\ell$ coefficients of our previous work with $M=m_b^{\rm pole}$, weighted by
$|V_{ub}|^2/|V_{cb}|^2$ and summed over $\ell$. The table lists operator coefficients and contains no $P_D$
term, whose coefficient $C_\sigma$ is given in section~\ref{sec:darwin}.

\begin{table}[!htbp]
\centering\small
\begin{tabular}{@{}ll@{}}
\toprule
Input & Value \\
\midrule
Scales & $\mu=M=4.8\,\mathrm{GeV}$, $z=0.1$ \\
Coupling & $\alpha_s(M)\simeq0.2160$, five-loop running from $\alpha_s(M_Z)=0.1181$ \\
CKM~\cite{Egner:2024lay} & $|V_{us}|=0.22498$, $|V_{cb}|=0.04197$, $|V_{ub}/V_{cb}|=0.08887$, $\delta=66.23^\circ$ \\
Leptons & $m_e=0$, $m_\mu=0.1057\,\mathrm{GeV}$, $m_\tau=1.777\,\mathrm{GeV}$ \\
$(c_1,c_2)$ & $(-0.1735,1.073)$ \\
$(c_1,c_2)_{\rm LO}$ & $(-0.2490,1.108)$ \\
$(c_3,c_4,c_5,c_6,c_{8G}^{(0)})$ & $(0.01261,-0.03335,0.008342,-0.03861,0.1483)$ \\
\bottomrule
\end{tabular}
\caption{Inputs of the coefficients. The weak coefficients are five-flavour NDR values at $\mu=M$ from
$M_W=80.379\,\mathrm{GeV}$ and $\overline m_t(M_W)=170\,\mathrm{GeV}$~\cite{Buchalla:1995vs}, at NLO except
$(c_1,c_2)_{\rm LO}$ and the leading effective dipole coefficient $c_{8G}^{(0)}$ in the phase of
eq.~\eqref{operators:penguins}.}
\label{tab:inputs}
\end{table}

\begin{table}[!tbp]
\centering\small
\setlength{\tabcolsep}{3.1pt}
\begin{tabular}{@{}cl *{10}{r}@{}}
\toprule
$q$ & Term & $P_1^{q,1}$ & $P_2^{q,1}$ & $P_3^{q,1}$ & $P_4^{q,1}$ & $P_5^{q,1}$ & $P_1^{q,8}$ & $P_2^{q,8}$ & $P_3^{q,8}$ & $P_4^{q,8}$ & $P_5^{q,8}$ \\
\midrule
$u$ & LO & $-631$ & $1.34$ & $-49.0$ & $0$ & $0$ & $15435$ & $0.0528$ & $-1.93$ & $0$ & $0$   \\
\cmidrule(l){2-12}
 & Tree$^2$ NLO & $-643$ & $-25.4$ & $-299$ & $-288$ & $182$ & $1335$ & $-94.9$ & $240$ & $304$ & $681$   \\
 & Penguin + eye & $-2.71$ & $0.273$ & $-1.29$ & $0.246$ & $-0.0906$ & $-8.78$ & $0.0166$ & $2.90$ & $2.92$ & $-0.560$   \\
 & Dipole & $0$ & $0$ & $0.125$ & $0.289$ & $-0.106$ & $0$ & $0$ & $0.441$ & $0.451$ & $-0.682$   \\
\cmidrule(l){2-12}
 & SL LO & $47.3$ & $0.768$ & $-23.3$ & $0$ & $0$ & $0$ & $0$ & $0$ & $0$ & $0$   \\
 & SL NLO & $0$ & $-0.141$ & $2.40$ & $0.934$ & $1.76$ & $8.09$ & $-2.72$ & $-7.10$ & $-5.61$ & $-0.792$   \\
\cmidrule(l){2-12}
 & Sum & $-1229$ & $-23.2$ & $-370$ & $-286$ & $184$ & $16769$ & $-97.6$ & $234$ & $302$ & $679$   \\
\midrule
$d$ & LO & $87.3$ & $2.56$ & $-42.4$ & $0$ & $0$ & $4942$ & $145$ & $-2399$ & $0$ & $0$   \\
\cmidrule(l){2-12}
 & Tree$^2$ NLO & $253$ & $-51.1$ & $-205$ & $-203$ & $154$ & $50.4$ & $-432$ & $-447$ & $-231$ & $158$   \\
 & Penguin + eye & $0.0700$ & $0.00711$ & $-0.0423$ & $0$ & $0$ & $-13.3$ & $0.843$ & $7.41$ & $0$ & $0$   \\
 & Dipole & $0$ & $0$ & $0$ & $0$ & $-0.197$ & $0.149$ & $0.0747$ & $0.444$ & $0.888$ & $0.148$   \\
\cmidrule(l){2-12}
 & Sum & $340.8$ & $-48.6$ & $-248$ & $-203$ & $153$ & $4979$ & $-286$ & $-2838$ & $-230$ & $158$   \\
\midrule
$s$ & LO & $87.8$ & $6.50$ & $-40.7$ & $0$ & $0$ & $4969$ & $368$ & $-2301$ & $0$ & $0$   \\
\cmidrule(l){2-12}
 & Tree$^2$ NLO & $261$ & $-84.1$ & $-208$ & $-209$ & $134$ & $63.9$ & $-617$ & $-436$ & $-181$ & $168$   \\
 & Penguin + eye & $1.60$ & $0.159$ & $-0.963$ & $0$ & $0$ & $-301$ & $20.3$ & $169$ & $0$ & $0$   \\
 & Dipole & $0$ & $0$ & $0$ & $0$ & $-4.50$ & $3.34$ & $1.67$ & $10.1$ & $20.2$ & $3.37$   \\
\cmidrule(l){2-12}
 & Sum & $350.3$ & $-77.5$ & $-250$ & $-209$ & $129$ & $4736$ & $-227$ & $-2558$ & $-160$ & $172$   \\
\bottomrule
\end{tabular}
\caption{Dimension-seven bottom coefficients through NLO for the inputs of table~\ref{tab:inputs}, in units
of $10^{-3}$, with the weak and CKM weights of eq.~\eqref{eq:width} and $|V_{cb}|^2$ factored out. LO and Tree$^2$ NLO are $C_{P_i}^{(0)}$ and
$\as C_{P_i}^{(1)}$ of eq.~\eqref{bottom:weak-summed}, and the penguin + eye and dipole rows follow from
appendix~\ref{app:coefficients}.}
\label{bottom:totals}
\end{table}

The penguin-like terms are therefore important only for a strange spectator. For $q=d,s$ the gluon of the weak eye and of the dipole produces a cut pair $r'\bar r'$, $r'=u,c$, in a colour octet, and the tree penguin mostly so, since its singlet part carries the small $3c_3+c_4$ or $3c_5+c_6$. This pair
interferes with the tree $b\to r'\bar r'q$. Hence the interference feeds the octet operators with the large $c_2$, while the singlet ones receive only the
colour-suppressed $c_1+c_2/3$ of eq.~\eqref{bottom:transition}. The penguin-like terms are thus sizeable only
in $P_{1,\ldots,4}^{s,8}$. In $C_{P_1^{s,8}}$ they exceed the Tree$^2$ NLO
correction by a factor of about five and reverse the sign of the full NLO shift, so they cannot be neglected. As a check, at dimension
six the interferences with $W_{3,\ldots,6,8G}$ reproduce refs.~\cite{Franco:2002fc,Beneke:1998sy,Beneke:2001ev},
and the connected difference of weak annihilation and Pauli interference agrees with
refs.~\cite{Beneke:2002rj,Moretti:2026lifetimeRatios}.

\begin{figure}[!tbp]
\centering
\includegraphics{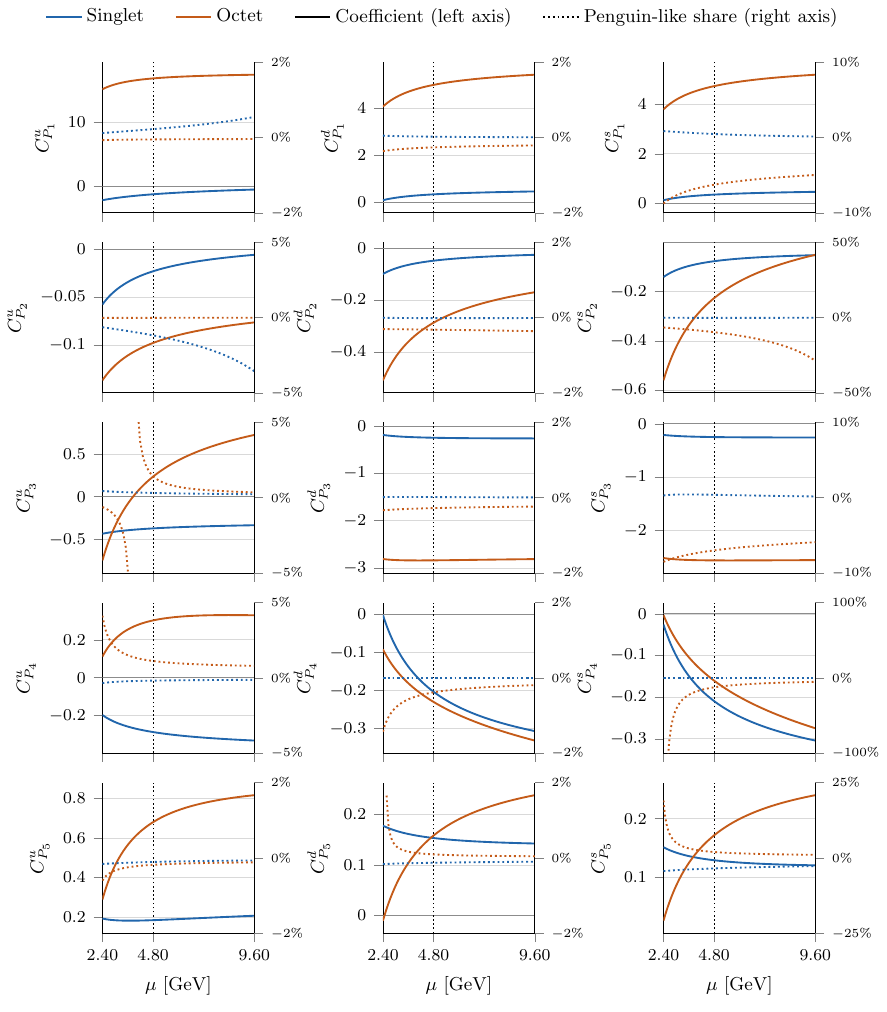}
\caption{Dimension-seven bottom coefficients of table~\ref{bottom:totals} at NLO (solid, left axis) and the
penguin-like terms in percent of them (dotted, right axis), for both colours and $P_1$ to $P_5$, with
$M=4.8\,\mathrm{GeV}$ and $z=0.1$. Near a zero of the coefficient the percentage
leaves the frame.}
\label{fig:b-coefficient-scales}
\end{figure}

Figure~\ref{fig:b-coefficient-scales} shows the coefficients of table~\ref{bottom:totals} for
$M/2\le\mu\le2M$, together with the share of the penguin-like terms. As $z$ is defined through pole masses,
it does not run and is kept at $z=0.1$, while the weak inputs are taken at each $\mu$. The shares fall with
$\mu$, since $c_{3,\ldots,6}$, $c_{8G}^{(0)}$ and $\as$ decrease while the current--current terms change
slowly. The shares in $C_{P_2^{s,8}}$ near $\mu=2M$ and in $C_{P_4^{s,8}}$ near $\mu=M/2$ are large only
because these coefficients approach zero there, while their penguin-like terms stay small.

For charm decay we replace $b\to c$ in the heavy fields and set $M=m_c^{\rm pole}$.
Table~\ref{tab:charm-interferences} gives the charm coefficients summed over the channels $c\to q_1u\bar q_3$,
$q_{1,3}=d,s$. Penguin-like terms arise only in $c\to du\bar d$ and $c\to su\bar s$, whose final states the
penguin can reproduce. The tree penguin and the dipole carry $V_{cb}^*V_{ub}$ and stay below $2\times10^{-5}$ of the
sums. The $d$ and $s$ eyes cancel by CKM unitarity up to a difference of order $V_{cs}^*V_{us}\,m_s^2/m_c^2$,
which is at most $0.051\%$ of the sums.

\begin{table}[!htbp]
\centering\small
\begin{tabular}{@{}cl *{10}{r}@{}}
\toprule
$q$ & Term & $P_1^{q,1}$ & $P_2^{q,1}$ & $P_3^{q,1}$ & $P_4^{q,1}$ & $P_5^{q,1}$ & $P_1^{q,8}$ & $P_2^{q,8}$ & $P_3^{q,8}$ & $P_4^{q,8}$ & $P_5^{q,8}$ \\
\midrule
$u$ & Sum & $397$ & $-132$ & $-330$ & $-188$ & $245$ & $7.89$ & $-750$ & $-853$ & $-308$ & $152$ \\
 & Ratio & $\sim0$ & $\sim0$ & $\sim0$ & $0$ & $\sim0$ & $-6.0$ & $\sim0$ & $\sim0$ & $\sim0$ & $\sim0$ \\
\midrule
$d$ & Sum & $-807$ & $-110$ & $-620$ & $-597$ & $135$ & $2762$ & $-197$ & $685$ & $939$ & $1355$ \\
 & Ratio & $418$ & $-59$ & $93$ & $-228$ & $-574$ & $-166$ & $-3.5$ & $557$ & $428$ & $-299$ \\
\midrule
$s$ & Sum & $822$ & $-164$ & $167$ & $617$ & $315$ & $1860$ & $-761$ & $-1570$ & $-861$ & $-387$ \\
 & Ratio & $409$ & $49$ & $340$ & $-220$ & $245$ & $246$ & $1.1$ & $242$ & $466$ & $-1046$ \\
\bottomrule
\end{tabular}
\caption{NLO corrections to the charm coefficients at $\mu=M=1.59\,\mathrm{GeV}$. The sums, in units of $10^{-3}$, are the NLO
corrections $\as C_{P_i}^{(1)}$ of eq.~\eqref{bottom:weak-summed} over all channels  plus the
penguin-like terms, with $|V_{cs}|^2$ factored out. The ratio is the sum of the tree-penguin, weak-eye and dipole
terms over the total  in units of
$|V_{cb}V_{ub}|^2/|V_{cd}|^2=4.85\times10^{-7}$.}
\label{tab:charm-interferences}
\end{table}

\subsection{Two-quark coefficients}
\label{sec:darwin}

Besides the four-quark operators, the spectator contribution contains the two-quark operators $Q_D$ and $P_D$, probed by one background gluon, and the operators $\boldsymbol R_{GG}$   by two. They arise from a loop, the
light-quark eye or the hard cut. Like the NLO correction, they are thus loop suppressed against
$\boldsymbol C_7\cdot\langle\boldsymbol P\rangle_H$, and $\boldsymbol C_{GG}\cdot\langle\boldsymbol R_{GG}\rangle_H$
starts at $O(\as)$.  

For $b\to u\bar u d'$ all cut masses vanish. With $l=\log(\mu^2/M^2)$, the weak rows $22$, $12$ and $11$, the
coefficients of $c_2^2$, $c_1c_2$ and $c_1^2$, are
\begin{eqnarray}
 (C_{D,22},C_{D,12},C_{D,11}) &=& \left(-6l-\frac92,\frac{17}{3},-6l-\frac92\right), \nonumber \\
 (C_{\sigma,22},C_{\sigma,12},C_{\sigma,11}) &=& -\left(\frac23l+\frac{37}{18}\right)(3,10,3). \label{darwin:massless}
\end{eqnarray}
The $C_D$ row agrees with the $\rho_D$ coefficients of ref.~\cite{Lenz:2020oce}. Appendix~\ref{app:darwin}
gives the other channels and the channel sums that form $C_D$ and $C_\sigma$.
We obtain $\boldsymbol C_{GG}$ from the cut forward graph with two background gluons on all lines, subtracting
the two-gluon eyes of the four-quark operators with the prescription of section~\ref{sec:operators}.
Appendix~\ref{app:gg} gives their closed forms for all channels and their values at the benchmark point.
Ref.~\cite{Mohamed:2026thesis} gives the two-gluon coefficients for $b\to c\bar ud$ and $b\to c\bar cs$,
including the four-quark matrix elements at $\mu=m_b$. In the terms proportional to $c_2^2$, the $\bar ud$
or $\bar cs$ pair is a colour singlet. When both gluons couple to this pair, they contribute only to
$R_E^{(1)}$ and $R_G^{(1)}$. The remaining $c_2^2$ coefficients agree with ours in both channels.
For $b\to c\bar ud$, the $c_2^2$ coefficients of $R_E$, $R_G$, $S_E$ and $S_B$ are three times the corresponding
coefficients for $b\to c\ell^-\bar\nu_\ell$ with a massless lepton~\cite{Mannel:2023yqf}.  

We integrate out charm at $\mu=M$, so the four-quark eye subtractions involve only $u,d,s$ spectator
flavours. To illustrate the charm-mass logarithm, we use the coefficient $C_{r_E}$ of $r_E$ in
$\boldsymbol C_{GG}\cdot\boldsymbol r_{GG}$, summed over the current--current weights $c_2^2$, $c_1c_2$
and $c_1^2$ with the CKM factors removed. For $b\to c\bar cs$, expanding eq.~\eqref{gg:cc} at small $z$ gives
\begin{equation}
 \begin{aligned}
  C_{r_E}^{(c\bar cs)}
  &= -16\left(c_2^2+\frac83c_1c_2\right)\log z
     -16\left(c_1^2+\frac23c_1c_2\right)l \\
  &\quad +\frac{16}{9}\left(6c_1^2-22c_1c_2-3c_2^2\right)+O(z).
 \end{aligned}
 \label{gg:rE-ccs}
\end{equation}
The term proportional to $l$ comes from the strange-quark eye subtraction. 
At first sight the coefficient for $b\to u\bar us$ appears to diverge as $m_u\to0$, since the cut
contains $\log z_u$ with $z_u=m_u^2/M^2$. On the effective-theory side, the $P^u$ eyes in
eq.~\eqref{darwin:eye-massive} supply $\log(\mu^2/m_u^2)$ with the opposite prefactor. Subtracting these
eyes in eq.~\eqref{scheme:matching-as} leaves $\log z_u+\log(\mu^2/m_u^2)=l$, together with their finite
parts $J$ of table~\ref{darwin:eyes}. In $C_{r_E}$ the two replace $\log z_u$ by $l-1$, and taking
$m_u\to0$ gives the result of eq.~\eqref{gg:uu}
\begin{equation}
 \begin{aligned}
  C_{r_E}^{(u\bar us)}
  &= -16\left(c_1^2+c_2^2+\frac{10}{3}c_1c_2\right)l  +\frac{32}{9}\left[3(c_1^2+c_2^2)+c_1c_2\right].
 \end{aligned}
 \label{gg:rE-uus}
\end{equation}
For a massless lepton, the same correspondence relates the charm-mass logarithm in $b\to c\ell^-\bar\nu_\ell$
to the scale logarithm in $b\to u\ell^-\bar\nu_\ell$~\cite{Fael:2019charm}. The charm-channel coefficients
are also given in ref.~\cite{Mannel:2023yqf}.

In charm decays the cut masses are negligible and $C_\sigma$ follows from eq.~\eqref{darwin:massless}. Its
nonleptonic part is proportional to $(3c_1+c_2)(c_1+3c_2)$ and nearly vanishes, so the $P_D$ term comes mostly
from semileptonic decays. It is the same for isospin partners and cancels in their width differences.

\subsection{Evolution of the matrix elements}
\label{sec:evolution}

 In both
dimensions the four-quark rows of $\boldsymbol\gamma^{(0)}$ of eq.~\eqref{darwin:eye-massive} are those of our
previous work with the eye columns of table~\ref{darwin:eyes}, and the rows of the two-field-strength operators are given in
eq.~\eqref{evolution:gamma-gg}. $\boldsymbol Q^q$ does not mix into $\boldsymbol P^q$, which carries
$1/M$, and our finite subtraction cancels the connected mixing of $\boldsymbol P^q$ into
$\boldsymbol Q^q$~\cite{Hovhannisyan:2025zev}. The matrix elements of $\boldsymbol Q^q$ and $\boldsymbol P^q$ therefore
evolve separately in full QCD from a hadronic scale $\mu_H$ to $M$, with
$\beta_0=9$ and $\alpha_s$ of three flavours.   The matrix elements at $M$ are
\begin{eqnarray}
 \langle\boldsymbol Q^q(M)\rangle_H &=& \boldsymbol U_{\rm 4q}(M,\mu_H)\langle\boldsymbol Q^q(\mu_H)\rangle_H
  +\boldsymbol U_{\rm eye}(M,\mu_H)\sum_f\langle\boldsymbol Q^f(\mu_H)\rangle_H, \nonumber\\
 \langle\boldsymbol P^q(M)\rangle_H &=& \boldsymbol U_{\rm 4q}(M,\mu_H)\langle\boldsymbol P^q(\mu_H)\rangle_H
  +\boldsymbol U_{\rm eye}(M,\mu_H)\sum_f\langle\boldsymbol P^f(\mu_H)\rangle_H \nonumber\\
 && {}+\frac12\Bigl(\int_{\mu_H}^{M}\frac{d\mu}{\mu}\,a_s(\mu)\Bigr)^2
  \boldsymbol\gamma^{(0)}_{P,GG}\,\boldsymbol\gamma^{(0)}_{GG,P}\sum_f\langle\boldsymbol P^f(\mu_H)\rangle_H,
 \label{evolution:six}
\end{eqnarray}
with $\boldsymbol U_{\rm 4q}(M,M)=1$ and $\boldsymbol U_{\rm eye}(M,M)=0$. We will explain the last term later.  
 Here $\boldsymbol U_{\rm eye}$ is new, generated by the penguin-like contractions, given by 
 \begin{equation}
 \boldsymbol U_{\rm eye}(M,\mu_H)=\frac13\bigl[\boldsymbol U^{(0)}_{\rm S}(M,\mu_H)-\boldsymbol U^{(0)}_{\rm 4q}(M,\mu_H)\bigr],
 \label{evolution:eye}
 \end{equation}
 where $\boldsymbol U^{(0)}_{\rm 4q}(\mu_2,\mu_1)=[\alpha_s(\mu_2)/\alpha_s(\mu_1)]^{\boldsymbol\gamma_{\rm 4q}/(2\beta_0)}$ is the LO evolution
 with the one-loop matrix $\boldsymbol\gamma_{\rm 4q}$. $\boldsymbol U^{(0)}_{\rm S}$, the LO evolution of the sum over the three
 light flavours, has $\boldsymbol\gamma_{\rm 4q}+3\boldsymbol\gamma_{\rm eye}$ in its place.
 With the rows ordered as
$(Q^q,Q_S^q,T^q,T_S^q)$ and $(P_1^{q,1},\ldots,P_5^{q,1},P_1^{q,8},\ldots,P_5^{q,8})$, the anomalous dimension reads 
\begin{eqnarray}
 \boldsymbol\gamma_{\rm eye}\sum_f\langle\boldsymbol Q^f\rangle_H &=& \frac{16}{27}\Bigl(1,-\frac12,-\frac16,\frac1{12}\Bigr)^{\rm T}
  \sum_f\Bigl\langle Q^f-2Q_S^f-\frac34T^f+\frac32T_S^f\Bigr\rangle_H, \label{evolution:gamma-eye-explicit}\\
 \boldsymbol\gamma_{\rm eye}\sum_f\langle\boldsymbol P^f\rangle_H &=& \frac19\,(-6,6,0,0,0,1,-1,0,0,12)^{\rm T}
  \sum_f\langle P_5^{f,8}\rangle_H,  \nonumber
\end{eqnarray}
 as can be read from table~\ref{darwin:eyes} and eq.~\eqref{darwin:eom}. 
Eq.~\eqref{evolution:eye} contains all insertions of the one-loop $\boldsymbol\gamma_{\rm eye}$. $\boldsymbol U_{\rm 4q}$
is known at NLO for $\boldsymbol Q$~\cite{Liu:charmDim7,Buras:1989xd,Buras:2000if} and at LO for
$\boldsymbol P$~\cite{Liu:charmDim7}.
 The two-loop $\boldsymbol\gamma_{\rm eye}$ in both dimensions and the two-loop $\boldsymbol\gamma_{\rm 4q}$ at
dimension seven are missing. In our numerical results we evolve the baryon matrix elements of $\boldsymbol P$ with
$\boldsymbol U^{(0)}_{\rm 4q}$ and $\boldsymbol U^{(0)}_{\rm S}$, and those of $\boldsymbol Q$ with the NLO $\boldsymbol U_{\rm 4q}$ and
the LO $\boldsymbol U_{\rm eye}$ of eq.~\eqref{evolution:eye}.  
The dimension-six matrix elements are therefore NLO in $\boldsymbol\gamma_{\rm 4q}$ and LO in $\boldsymbol\gamma_{\rm eye}$,
and so is $\langle Q_D\rangle_H$ of eq.~\eqref{darwin:eom}.  
Charm, integrated out at $\mu=M$, enters only the coefficients, through
$z$, and the logarithms of $M/m_c$ are not resummed. An evolution in HQET would use the hybrid anomalous
dimensions of the static quark, which our full-QCD evolution does not include.

In $\boldsymbol\gamma^{(0)}_{GG,P}$, a gluon on the heavy line probes $R_E$ and $R_E^{(1)}$ off the forward limit,
where the heavy quark no longer carries $Mv$. There we use the covariant operators
\begin{eqnarray}
 R_E &=& -\frac{g_s^2}{2M^2}\bigl(\bar b\,t^At^B\gamma^{(\alpha}i\overleftrightarrow D^{\beta)}b\bigr)
   G^A_{\alpha\nu}G^B{}_\beta{}^\nu, \nonumber \\
 R_E^{(1)} &=& \frac{g_s^2}{2M^2}\bigl(\bar b\,\gamma^{(\alpha}i\overleftrightarrow D^{\beta)}b\bigr)
   G^A_{\alpha\nu}G^A{}_\beta{}^\nu, \label{evolution:covariant-RE}
\end{eqnarray}
with the derivatives on the heavy fields only. They reduce to eq.~\eqref{darwin:rpi-definitions} in forward
matrix elements, where $\bar b\gamma^{(\alpha}i\overleftrightarrow D^{\beta)}b\to2Mv^\alpha v^\beta\bar bb$.
Since the coefficients of $\boldsymbol R_{GG}$ start at one loop, the finite parts $J$ of their one-loop matrix
elements enter beyond NLO, and we give only $\boldsymbol\gamma^{(0)}$.
  With $\langle\boldsymbol R_{GG}(\mu_H)\rangle_H=0$, we keep
$\langle\boldsymbol R_{GG}\rangle_H$ to one power of the evolution logarithm, which gives
\begin{equation}
 \frac{\langle\boldsymbol R_{GG}(\mu)\rangle_H}{g_s^2}=-\int_{\mu_H}^{\mu}\frac{d\mu'}{\mu'}\,a_s(\mu')\,
 \boldsymbol\gamma^{(0)}_{GG,P}\sum_f\langle\boldsymbol P^f(\mu_H)\rangle_H,
 \label{evolution:rgg}
\end{equation}
where $\boldsymbol\gamma^{(0)}_{GG,P}$ has rows for $R_E$, $R_G$, $S_E$, $S_B$, $R_E^{(1)}$ and $R_G^{(1)}$, divided by
$g_s^2$, and columns for $P_1^{q,1},\ldots,P_5^{q,1}$ and $P_1^{q,8},\ldots,P_5^{q,8}$. It reads
{\setlength{\arraycolsep}{3.5pt}\begin{equation}
 \boldsymbol\gamma^{(0)}_{GG,P}=\begin{pmatrix}
 -\frac{56}{81} & -\frac{56}{81} & 0 & -\frac{49}{81} & 0 & -\frac{22}{27} & -\frac{22}{27} & 0 & -\frac{77}{108} & -\frac{7}{18}\\[3pt]
 0 & 0 & 0 & -\frac{28}{9} & 0 & 0 & 0 & 0 & -\frac{11}{3} & 0\\[3pt]
 \frac49 & -\frac49 & \frac29 & \frac19 & 0 & -\frac13 & \frac13 & -\frac16 & -\frac1{12} & \frac12\\[3pt]
 0 & 0 & \frac43 & \frac23 & 0 & 0 & 0 & -1 & -\frac12 & 0\\[3pt]
 \frac{32}{27} & \frac{32}{27} & 0 & \frac{28}{27} & 0 & \frac{64}{9} & \frac{64}{9} & 0 & \frac{56}{9} & \frac23\\[3pt]
 0 & 0 & 0 & \frac{16}{3} & 0 & 0 & 0 & 0 & 32 & 0
 \end{pmatrix}.
 \label{evolution:gamma-gg}
\end{equation}}%
Its last column contains the mixing into $P_D/g_s^2$ through eq.~\eqref{darwin:eom}, and its $R_E$ and
$R_E^{(1)}$ entries refer to the covariant operators of eq.~\eqref{evolution:covariant-RE}. As in $\boldsymbol U^{(0)}_{\rm 4q}$, we take
$-\int_{\mu_H}^{\mu}a_s\,d\mu'/\mu'=\log[\alpha_s(\mu)/\alpha_s(\mu_H)]/(2\beta_0)$. Through the two-gluon columns $\boldsymbol\gamma^{(0)}_{P,GG}$ of
table~\ref{darwin:eyes}, these matrix elements return to $\langle\boldsymbol P\rangle_H$, which gives the last term of
eq.~\eqref{evolution:six}.

\section{Changes in bottom-hadron lifetime ratios}
\label{sec:lifetime-differences}

\begin{figure}[!htbp]
\centering
\includegraphics{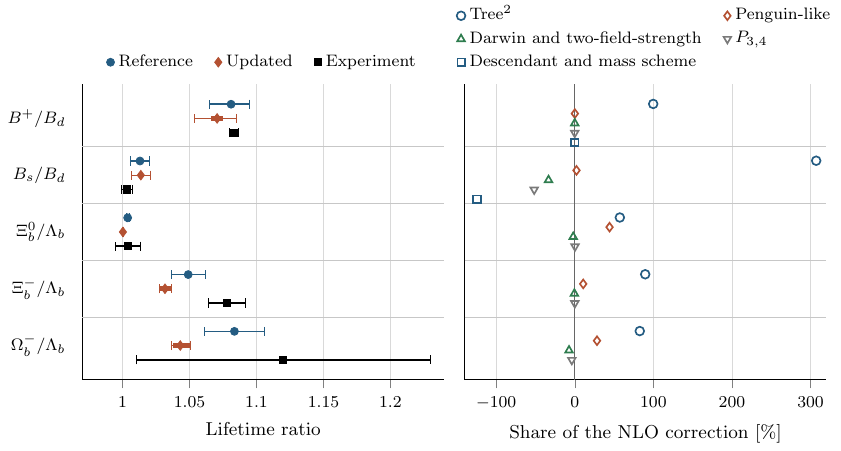}
\caption{Left: reference ratios, updated ratios with the total shift and
measurements~\cite{ParticleDataGroup:2026,LHCb:Xi0Lifetime2025,LHCb:2014qsd,LHCb:2014chk,LHCb:2014wqn,LHCb:2016coe}. The thick orange bars
show the scale and input variations, and the thin ones include the reference errors{, for the baryons those of $\mu_\pi^2$, $\mu_G^2$ and $m_c$}. Right: the Tree$^2$, penguin-like, two-quark ($Q_D$, $P_D$ and $\boldsymbol R_{GG}$), $P_{3,4}$ and, for the mesons, descendant and mass-scheme parts of the NLO dimension-seven correction, in percent of their sum, so that each row adds up to $100\%$.}
\label{fig:b-lifetime-ratios}
\end{figure}

We now update the lifetime ratios of $B$ mesons and $b$ baryons with the coefficients of
sections~\ref{sec:bottom} and~\ref{sec:darwin}, along the lines of our previous work~\cite{Liu:charmDim7}. {The semileptonic channels enter the four-quark coefficients only through $b\to u\ell^-\bar\nu_\ell$,
suppressed by $|V_{ub}/V_{cb}|^2$, and the two-quark coefficients through $b\to c\ell^-\bar\nu_\ell$. With the
bag-model matrix elements the dimension-seven NLO terms change the electron width of the $b$ baryons by less than
$2\times10^{-5}$ of it.} Since
$\tau(H)/\tau(H')=1+\tau(H)[\Gamma(H')-\Gamma(H)]$, we quote in percent the changes of the dimension-seven term
$R_7$ of $\tau(H)[\Gamma(H')-\Gamma(H)]$ at fixed $\tau(H)$, with $\tau(B^+)$ or $\tau(B_s)$ for the mesons and
$\tau(\Xi_b^0)$, $\tau(\Xi_b^-)$ or $\tau(\Omega_b^-)$ for the baryons. Let $R_7^{(0)}$ and $R_7^{\rm NLO}$ be this term with the LO and NLO coefficients $\boldsymbol C_7$
and the same matrix elements, and $R_7^{\rm ref}$ the LO term of the reference,
ref.~\cite{Egner:2024lay} for the mesons and ref.~\cite{Cheng:2023jpz} for the baryons. The shift is
\begin{equation}
 \delta R_7=R_7^{\rm NLO}-R_7^{\rm ref}.
 \label{lifetime:deltaR}
\end{equation}
For the mesons our $R_7^{(0)}$ is in the pole scheme and the LO term of ref.~\cite{Egner:2024lay} in the kinetic
scheme. We keep the latter and include their difference at first order in the one-loop mass relations, the order
of the NLO correction. We call the coefficient
part of $R_7^{\rm NLO}-R_7^{(0)}$ the coefficient correction. Each ratio keeps the pole
masses of its reference, and table~\ref{tab:hadronic-inputs} lists the hadronic inputs. Table~\ref{tab:lifetime-ratios} and
figure~\ref{fig:b-lifetime-ratios} summarize the results, the reference, updated and measured ratios and the parts of
the NLO correction. Sections~\ref{sec:meson-updates} and~\ref{sec:bottom-baryons} give the details for the mesons and the
baryons.

\begin{table}[!bp]
\centering\small
\setlength{\tabcolsep}{5pt}
\begin{tabular}{@{}lll@{}}
\toprule
Input & $B$ mesons & $b$ baryons \\
\midrule
Pole mass $M$ & $4.820(12)\,\mathrm{GeV}$ & $4.70(10)\,\mathrm{GeV}$ \\
Charm mass & $m_c=1.55\,\mathrm{GeV}$ & $m_c=1.59{(9)}\,\mathrm{GeV}$ \\
LO reference masses & $m_b^{\rm kin}(1\,\mathrm{GeV})=4.573\,\mathrm{GeV}$ & -- \\
 & $\overline m_c(m_b^{\rm kin})=0.9046\,\mathrm{GeV}$ & \\
Strange mass & $\overline m_s(2\,\mathrm{GeV})=92.74\,\mathrm{MeV}$~\cite{ParticleDataGroup:2026} & $\overline m_s(2\,\mathrm{GeV})=0.09\,\mathrm{GeV}$ \\
Hadron masses & $M_{B^+}=M_{B_d}=5.27965\,\mathrm{GeV}$ & -- \\
 & $M_{B_s}=5.36688\,\mathrm{GeV}$ & \\
Binding energies & $\bar\Lambda_{u,d}=0.50(10)\,\mathrm{GeV}$ & -- \\
 & $\bar\Lambda_s=0.60(10)\,\mathrm{GeV}$ & \\
Decay constants & $f_B=0.1900(13)\,\mathrm{GeV}$ & -- \\
 & $f_{B_s}=0.2303(13)\,\mathrm{GeV}$ & \\
Bag radii & -- & $(4.60,4.71,4.77)\,\mathrm{GeV}^{-1}$ for $(\Lambda_b,\Xi_b,\Omega_b)$ \\
Bag masses & -- & $(m_{u,d},m_s,m_b)=(0,0.279,5.093)\,\mathrm{GeV}$ \\
Light-quark energies & -- & $E_{u,d}=0.32\,\mathrm{GeV}$, $E_s=0.50\,\mathrm{GeV}$ \\
Low-energy coupling & \multicolumn{2}{l}{five loops from $\alpha_s^{(3)}(1\,\mathrm{GeV})=0.495$~\cite{Cheng:2023jpz}} \\
Normalization & $\tau(B^+)=1.638\,\mathrm{ps}$ & $\tau(\Xi_b^0,\Xi_b^-,\Omega_b^-)=(1.486,1.553,1.604)\,\mathrm{ps}$ \\
 & $\tau(B_s)=1.515\,\mathrm{ps}$ & \\
\bottomrule
\end{tabular}
\caption{Hadronic inputs of section~\ref{sec:lifetime-differences}. The meson inputs follow
ref.~\cite{Egner:2024lay}. The error of its $M$ is that of the kinetic mass from which it is derived, and
$\tau(B_s)$ is the inverse of the mean width~\cite{ParticleDataGroup:2026}. The baryon inputs   come from the bag-model mass spectra of
refs.~\cite{Zhang:2021yul,Cheng:2023jpz}, and their lifetimes are $\tau(\Lambda_b)=1.48\,\mathrm{ps}$ of ref.~\cite{Cheng:2023jpz} times the reference ratios. }
\label{tab:hadronic-inputs}
\end{table}

\begin{table}[!bp]
\centering\small
\setlength{\tabcolsep}{3pt}
\begin{tabular}{@{}l rrrrr@{}}
\toprule
 & \multicolumn{5}{c}{$\tau(H)/\tau(H')-1$ [\%]} \\
\cmidrule(l){2-6}
 & $B^+/B_d$ & $B_s/B_d$ & $\Xi_b^0/\Lambda_b$ & $\Xi_b^-/\Lambda_b$ & $\Omega_b^-/\Lambda_b$ \\
\midrule
Reference~\cite{Egner:2024lay,Cheng:2023jpz} & $8.1^{+1.4}_{-1.6}$ & $1.3\pm0.7$ & $0.4\pm0.1$ & $4.9\pm1.3$ & $8.4\pm2.2$ \\
Updated & $7.1^{+1.5}_{-1.7}$ & $1.4\pm0.7$ & {$0.03\pm 0.06 $} & {$3.2^{+0.5}_{-0.4}$} & {$4.3^{+0.8}_{-0.6}$} \\
Experiment~\cite{ParticleDataGroup:2026,LHCb:Xi0Lifetime2025,LHCb:2014qsd,LHCb:2014chk,LHCb:2014wqn,LHCb:2016coe}  & $8.32\pm0.34$ & $0.3\pm0.4$ & $0.4\pm0.9$ & $7.8\pm1.4$ & $12\pm11$ \\
\midrule
\multicolumn{6}{@{}l}{Dimension-seven term}\\
$R_7^{\rm ref}$ & $-0.507$ & $-0.0007$ & $+0.226$ & $+0.472$ & $+1.462$ \\
Tree$^2$ & $-1.04$ & $+0.197$ & $+0.0086$ & $+0.059$ & $+0.114$ \\
Penguin-like & $-0.0015$ & $+0.0014$ & $+0.0067$ & $+0.0071$ & $+0.039$ \\
Two-quark operators & $0$ & $-0.021$ & {$+2\times10^{-4}$} & {$+2\times10^{-4}$} & {$-0.0095$} \\
\cmidrule(l){2-6}
$\delta R_7$ & $-1.04^{+0.47}_{-0.45}$ & $+0.064^{+0.035}_{-0.027}$
 & $-0.258^{+0.007}_{-0.006}$ & $-0.303^{+0.028}_{-0.030}$ & {$-1.593^{+0.043}_{-0.031}$} \\
$\delta R_6$ & -- & -- & $+0.086$ & $-1.17$ & $-2.51$ \\
\bottomrule
\end{tabular}
\caption{Lifetime ratios $\tau(H)/\tau(H')-1$ and the dimension-seven term in percent. Besides the listed
rows, $\delta R_7$ contains the   strange-mass terms of $P_{3,4}$, the $\boldsymbol R_{GG}$ terms and the other terms
described in the text. $\delta R_6$ is the change due to the updated dimension-six matrix elements. The errors of
$\delta R_7$ combine in quadrature the variations of $\mu$, of $\mu_H$ for the baryons, and of the inputs.}
\label{tab:lifetime-ratios}
\end{table}

\subsection{\texorpdfstring{$B$}{B} mesons}
\label{sec:meson-updates}

We recalculate the dimension-seven term at NLO in the pole scheme and keep the LO term of
ref.~\cite{Egner:2024lay}. As in eq.~(3.5) of our previous work~\cite{Liu:charmDim7}, the dimension-seven width of a
meson $H$ changes by
\begin{eqnarray}
 \delta\Gamma_7(H) &=& \frac{G_F^2|V_{cb}|^2M^2}{6\pi}\biggl\{\sum_q\as\Bigl[\boldsymbol C_7^{q,(1)}\cdot\langle\boldsymbol P^q\rangle_H
  +\boldsymbol C_6^{q,(1)}\cdot\langle\boldsymbol Q^q\rangle_H\big|_{M^{-1}}\Bigr. \\
 && \Bigl.{}+2C_F(4+3l)\,C_{Q_S}^{q,(0)}\langle Q_S^q\rangle_H\big|_{M^{-1}}\Bigr]  +\frac{C_D-2C_\sigma}{32\pi^2}\,\langle P_D\rangle_H\biggr\}+\delta\Gamma_{\rm mass}(H), \nonumber 
 \label{meson:dgamma}
\end{eqnarray}
and $\delta R_7=\tau(H)[\delta\Gamma_7(H')-\delta\Gamma_7(H)]$. Here $\boldsymbol C^{q,(1)}$ are summed over the weak rows as in
eq.~\eqref{bottom:weak-summed} and include the penguin-like terms of table~\ref{bottom:totals}. The
last term in the braces is the increment of the two-quark operators $Q_D$ and $P_D$ at fixed $\rho_D$, from
eq.~\eqref{darwin:matrix-elements}. {For the mesons we drop $\boldsymbol R_{GG}$, so the $\rho_D$ of ref.~\cite{Egner:2024lay} equals that of eq.~\eqref{darwin:matrix-elements}.}
In the QCD basis the LO term of the reference contains the scalar descendant $\langle\boldsymbol Q^q\rangle_H|_{M^{-1}}$, whose
NLO increment is the second and third terms in the brackets. As in appendix~C.1 of our previous work with $c\to b$,
the matrix elements are those of VIA at the coefficient scale without evolution
\begin{eqnarray}
 \langle\boldsymbol P^q\rangle_H &=& \frac{f_H^2M_H}{2M}\Bigl(-\bar\Lambda_q,2\bar\Lambda_q,-2m_q,m_q,\tfrac23(\bar\Lambda_q-m_q),
  0,0,0,0,\tfrac89(\bar\Lambda_q-m_q)\Bigr), \nonumber\\
 \langle\boldsymbol Q^q\rangle_H\big|_{M^{-1}} &=& \frac{f_H^2M_H}{2M}\bigl(0,2(\bar\Lambda_q-m_q),0,0\bigr),
 \label{meson:via}
\end{eqnarray}
with the decay constants $f_H$ and the meson masses $M_H$ of table~\ref{tab:hadronic-inputs} and $m_q=\overline m_q(\mu)$, so that $P_{3,4}$ contribute only to $B_s$. By
eq.~\eqref{darwin:eom}, $\langle P_D\rangle_H=-\frac89g_s^2(\bar\Lambda_q-m_q)f_H^2M_H/(2M)$. The LO term of
ref.~\cite{Egner:2024lay} uses $m_b^{\rm kin}$ and $\overline m_c(m_b^{\rm kin})$ of table~\ref{tab:hadronic-inputs}. At first order in
the one-loop mass relations the shift is
\begin{eqnarray}
 \delta\Gamma_{\rm mass}(H) &=& \Bigl(\delta m_b\frac{\partial}{\partial M}+\delta m_c\frac{\partial}{\partial m_c}\Bigr)\Gamma_7^{(0)}(H), \nonumber\\
 \delta m_b &=& \frac{\alpha_s}{\pi}\Bigl(\frac{16}{9}\mu_{\rm cut}+\frac{2\mu_{\rm cut}^2}{3m_b^{\rm kin}}\Bigr),\qquad
 \delta m_c=\frac{\alpha_s}{\pi}\,\overline m_c\Bigl(\frac43+\log\frac{(m_b^{\rm kin})^2}{\overline m_c^2}\Bigr),
 \label{meson:mass}
\end{eqnarray}
with $\mu_{\rm cut}=1\,\mathrm{GeV}$, where $\Gamma_7^{(0)}$ is the LO dimension-seven width including the scalar descendant,
evaluated at the masses of the reference with $M\langle\boldsymbol P^q\rangle_H$ fixed. The strange mass needs no shift, since it is
$\overline m_s(\mu)$ in the operators of eq.~\eqref{operators:dimension-seven} and in eq.~\eqref{meson:via}.  The reference fixes its LO term at one
scale, so we take the scale displacements of $R_7^{\rm NLO}$ as the scale error of the shift. Over $2.4\le\mu\le9.6\,\mathrm{GeV}$ the NLO coefficients reduce the scale variation of the nonleptonic dimension-seven term
of $B^+$ by a factor of $1.9$, at fixed VIA matrix elements.

In table~\ref{tab:lifetime-ratios} the penguin-like terms are small for the mesons, $0.1\%$ of the coefficient correction
for $\tau(B^+)/\tau(B_d)$ and $0.8\%$ for $\tau(B_s)/\tau(B_d)$. For a strange spectator the large penguin-like
coefficients of table~\ref{bottom:totals} multiply $P_{1,\ldots,4}^{s,8}$, whose matrix elements vanish in VIA. VIA was already a problem for the
$D$ mesons of our previous work~\cite{Liu:charmDim7}, and as there our meson result is not complete. It lacks
$\langle\boldsymbol P^q\rangle_H^{(1)}$, the first-power part of $\langle\boldsymbol Q^q\rangle_H^{(1)}$ beyond VIA and the
octet matrix elements that multiply these coefficients.  The Tree$^2$ terms dominate $\delta R_7$ for
$\tau(B^+)/\tau(B_d)$, and the NLO correction is twice the LO term $R_7^{\rm ref}$. Its $\delta R_7=-1.04\%$ is three times the
experimental error and moves the ratio to $1.071$, $0.8\sigma$ below the measurement. For $\tau(B_s)/\tau(B_d)$ the
LO term is helicity suppressed, and $\delta R_7=+0.064\%$ is $16\%$ of the experimental error.

For the $D$ mesons we contract the penguin-like terms of table~\ref{tab:charm-interferences} with the VIA matrix elements
of our previous work. They change the widths of $D^+$ and $D_s^+$ by $-1.0\times10^{-5}$ and $+1.7\times10^{-5}\,\mathrm{ps}^{-1}$,
about $2\times10^{-5}$ of the NLO dimension-seven term and $0.002\sigma$ of the measured lifetimes, and that of $D^0$ by
far less. They are numerically unimportant.

\subsection{Bottom baryons}
\label{sec:bottom-baryons}

As in our previous work, we also replace the dimension-six four-quark and leading Darwin terms of the reference
with ours, now with the penguin-like terms of section~\ref{sec:bottom}, the $C_D$ of section~\ref{sec:darwin} and the
evolved matrix elements of table~\ref{tab:hadronic}, which gives $\delta R_6$. {The two-quark terms of $\delta R_7$ contain $-C_\sigma\langle P_D\rangle_H$ and the $\boldsymbol C_{GG}$ term. We recalculate the updated ratios with the kinetic and chromomagnetic terms of ref.~\cite{Cheng:2023jpz}.}

We take the valence matrix elements at $\mu_H=1\,\mathrm{GeV}$ from the homogeneous bag model~\cite{Cheng:2023jpz}, based on the MIT bag model~\cite{Chodos:1974je},   with the inputs of
table~\ref{tab:hadronic-inputs}. The antisymmetric colour wave function gives
$\langle P_i^{q,8}\rangle_H=-\frac23\langle P_i^{q,1}\rangle_H$. In $P_{3,4}^{q,{\rm c}}$ we keep
$m_s=\overline m_s(\mu_H)$ and set $m_u=m_d=0$. We evolve the matrix elements as in
section~\ref{sec:evolution}, with $M$ there replaced by $\mu$.     Table~\ref{tab:hadronic} gives the matrix elements.  As for the mesons, $\langle P_D\rangle_H$ follows from
eq.~\eqref{darwin:eom} with the three-flavour $g_s^2(\mu)$. 
The reference ratios are those of eq.~(61) of ref.~\cite{Cheng:2023jpz}. The independent HQE analysis of ref.~\cite{Gratrex:2023pfn} takes the valence matrix elements from the non-relativistic constituent quark model, for example $\langle Q^u\rangle_{\Lambda_b}=-0.018\,\mathrm{GeV}^3$ at $4.5\,\mathrm{GeV}$, $2.8$ times ours at $4.8\,\mathrm{GeV}$, and covers the dimension-seven terms by an uncertainty of $15\%$ of the dimension-six ones.  One at a time and with the reference subtraction fixed, we vary $\mu_H$ over
$0.8$--$1.2\,\mathrm{GeV}$, $M$ at fixed bag wave functions and the common normalization of the bag-model
overlaps by $\pm10\%${, and $\mu_\pi^2$ and $\mu_G^2$ within the errors of ref.~\cite{Cheng:2023jpz}}.

\begin{table}[!tbp]
\centering\small
\setlength{\tabcolsep}{4pt}
\begin{tabular}{@{}l r r r r@{}}
\toprule
 & $\Lambda_b:u,d$ & $\Xi_b:u,d$ & $\Xi_b:s$ & $\Omega_b:s$\\
\midrule
\multicolumn{5}{@{}l}{$\mu_H=1\,\mathrm{GeV}$}\\
$\langle Q^q\rangle_H$ & $-5.48$ & $-5.09$ & $-6.03$ & $-34.29$ \\
$\langle Q_S^q\rangle_H$ & $2.73$ & $2.54$ & $3.01$ & $-4.74$ \\
$\langle T^q\rangle_H$ & $3.65$ & $3.40$ & $4.02$ & $22.86$ \\
$\langle T_S^q\rangle_H$ & $-1.82$ & $-1.70$ & $-2.01$ & $3.16$ \\
$\langle P_1^{q,1}\rangle_H$ & $-0.37$ & $-0.35$ & $-0.64$ & $-3.65$ \\
$\langle P_2^{q,1}\rangle_H$ & $-0.37$ & $-0.35$ & $-0.64$ & $1.01$ \\
$\langle P_3^{q,1}\rangle_H$ & $0$ & $0$ & $0.12^{+0.02}_{-0.01}$ & $-0.29^{+0.02}_{-0.04}$ \\
$\langle P_4^{q,1}\rangle_H$ & $0$ & $0$ & $-0.26^{+0.02}_{-0.04}$ & $-0.53^{+0.04}_{-0.08}$ \\
$\langle P_5^{q,1}\rangle_H$ & $0.04$ & $0.04$ & $0.06$ & $-1.62$ \\
$\langle P_1^{q,8}\rangle_H$ & $0.25$ & $0.23$ & $0.43$ & $2.43$ \\
$\langle P_2^{q,8}\rangle_H$ & $0.25$ & $0.23$ & $0.43$ & $-0.67$ \\
$\langle P_3^{q,8}\rangle_H$ & $0$ & $0$ & $-0.08(1)$ & $0.19^{+0.03}_{-0.01}$ \\
$\langle P_4^{q,8}\rangle_H$ & $0$ & $0$ & $0.18^{+0.03}_{-0.01}$ & $0.35^{+0.05}_{-0.03}$ \\
$\langle P_5^{q,8}\rangle_H$ & $-0.03$ & $-0.03$ & $-0.04$ & $1.08$ \\
\midrule
\multicolumn{5}{@{}l}{$\mu=4.8\,\mathrm{GeV}$}\\
$\langle Q^q\rangle_H$ & $-6.50^{+0.19}_{-0.29}$ & $-5.95^{+0.16}_{-0.22}$ & $-7.26^{+0.23}_{-0.36}$ & $-46.69^{+2.59}_{-4.67}$ \\
$\langle Q_S^q\rangle_H$ & $5.32^{+1.67}_{-0.71}$ & $4.88^{+1.51}_{-0.64}$ & $5.93^{+1.89}_{-0.80}$ & $-11.46^{+1.84}_{-4.30}$ \\
$\langle T^q\rangle_H$ & $4.83^{+0.38}_{-0.23}$ & $4.47^{+0.34}_{-0.21}$ & $5.34^{+0.44}_{-0.26}$ & $31.64^{+3.28}_{-1.83}$ \\
$\langle T_S^q\rangle_H$ & $-1.51^{+0.12}_{-0.06}$ & $-1.40^{+0.12}_{-0.06}$ & $-1.67^{+0.13}_{-0.07}$ & $2.86^{+0.06}_{-0.12}$ \\
$\langle P_1^{q,1}\rangle_H$ & $-0.54^{+0.03}_{-0.05}$ & $-0.50^{+0.03}_{-0.05}$ & $-0.90^{+0.04}_{-0.07}$ & $-4.72^{+0.18}_{-0.28}$ \\
$\langle P_2^{q,1}\rangle_H$ & $-0.92^{+0.14}_{-0.31}$ & $-0.85^{+0.13}_{-0.29}$ & $-1.53^{+0.22}_{-0.49}$ & $2.48^{+0.88}_{-0.39}$ \\
$\langle P_3^{q,1}\rangle_H$ & $0$ & $0$ & $0.04^{+0.02}_{-0.05}$ & $-0.91^{+0.21}_{-0.50}$ \\
$\langle P_4^{q,1}\rangle_H$ & $0$ & $0$ & $-0.09^{+0.05}_{-0.02}$ & $0.05^{+0.28}_{-0.12}$ \\
$\langle P_5^{q,1}\rangle_H$ & $0.04$ & $0.04$ & $0.13^{+0.03}_{-0.02}$ & $-1.29^{+0.11}_{-0.06}$ \\
$\langle P_1^{q,8}\rangle_H$ & $0.21$ & $0.20$ & $0.35(1)$ & $1.82^{+0.08}_{-0.11}$ \\
$\langle P_2^{q,8}\rangle_H$ & $0.16^{+0.01}_{-0.00}$ & $0.15^{+0.01}_{-0.00}$ & $0.28(1)$ & $-0.37^{+0.05}_{-0.04}$ \\
$\langle P_3^{q,8}\rangle_H$ & $0$ & $0$ & $-0.07^{+0.01}_{-0.02}$ & $0.06^{+0.02}_{-0.06}$ \\
$\langle P_4^{q,8}\rangle_H$ & $0$ & $0$ & $0.21^{+0.06}_{-0.03}$ & $0.58^{+0.23}_{-0.10}$ \\
$\langle P_5^{q,8}\rangle_H$ & $-0.02$ & $-0.02$ & $-0.04^{+0.00}_{-0.01}$ & $0.85^{+0.05}_{-0.11}$ \\
$\langle R_E\rangle_H/g_s^2$ & $-0.01$ & $-0.01$ & $-0.01$ & $0.00$ \\
$\langle R_G\rangle_H/g_s^2$ & $0$ & $0$ & $-0.01^{+0.00}_{-0.01}$ & $-0.02^{+0.00}_{-0.01}$ \\
$\langle S_E\rangle_H/g_s^2$ & $0.00$ & $0.00$ & $0.00$ & $0.13^{+0.05}_{-0.03}$ \\
$\langle S_B\rangle_H/g_s^2$ & $0$ & $0$ & $0.00$ & $0.05^{+0.03}_{-0.01}$ \\
$\langle R_E^{(1)}\rangle_H/g_s^2$ & $-0.13^{+0.03}_{-0.05}$ & $-0.12^{+0.02}_{-0.04}$ & $-0.26^{+0.05}_{-0.10}$ & $-0.57^{+0.12}_{-0.22}$ \\
$\langle R_G^{(1)}\rangle_H/g_s^2$ & $0$ & $0$ & $-0.20^{+0.05}_{-0.11}$ & $-0.41^{+0.10}_{-0.22}$ \\
\bottomrule
\end{tabular}
\caption{Baryon valence matrix elements in $10^{-3}\,\mathrm{GeV}^3$ at $\mu_H=1\,\mathrm{GeV}$ and after the three-flavour
evolution to $\mu=4.8\,\mathrm{GeV}$, with the NLO $\boldsymbol U_{\rm 4q}$ for $\boldsymbol Q$. The errors give the range for $\mu_H=0.8$--$1.2\,\mathrm{GeV}$. The column
$\Omega_b:s$ counts both strange quarks. The two-field-strength rows are generated by the evolution from
$\langle\boldsymbol R_{GG}(\mu_H)\rangle_H=0$ through eq.~\eqref{evolution:rgg}. Each column gives the part from its flavour.}
\label{tab:hadronic}
\end{table}

The baryon matrix elements come from one model. For $b\to c$ transitions the spectator interaction is
symmetric under $s\leftrightarrow d$ up to the phase-space difference of $c\bar c$ and $c\bar u$ pairs, so that
$\Gamma(\Lambda_b)=\Gamma(\Xi_b^0)$ in the U-spin limit~\cite{Voloshin:1999pz,Voloshin:2019ngb}. The ratio
\begin{equation}
 R_U=\frac{\tilde\Gamma(\Xi_b^0)-\tilde\Gamma(\Xi_b^-)}{\Gamma(\Lambda_b)-\tilde\Gamma(\Xi_b^-)},
 \label{eq:uspin-ratio}
\end{equation}
is then one   in this limit~\cite{Voloshin:1999ax}{, up to CKM-suppressed penguin-like terms,} with  $\tilde\Gamma(\Xi_b)=\Gamma(\Xi_b)[1-\mathcal B(\Xi_b\to\Lambda_b\pi)]$.
The subtractions are needed as 
in $\Xi_b\to\Lambda_b\pi$ the strange quark decays and the $b$ quark is a spectator, so the HQE of $b$ decays
cannot capture these decays.  With the measured
$\mathcal B(\Xi_b^-\to\Lambda_b\pi^-)=0.89(31)\%$~\cite{LHCb:2023tma}, the predicted
$\mathcal B(\Xi_b^0\to\Lambda_b\pi^0)=2.6(3)\times10^{-3}$~\cite{Cheng:2022jbr}, we have that 
\begin{equation}
 R_U^{\rm exp}=0.91(14)_{\tau(\Xi_b^0)}(7)_{\tau(\Lambda_b)}(2)_{\tau(\Xi_b^-)},
 \label{eq:uspin-data}
\end{equation}
where the errors of the branching fractions add less than $0.005$. The updated ratios give {$R_U=0.99(2)$,
$0.4\sigma$ below the U-spin limit}, and those of ref.~\cite{Gratrex:2023pfn} give $R_U=0.97$. {The updated $\tau(\Xi_b^-)/\tau(\Lambda_b)=1.032(5)$ lies $3.1\sigma$ below the measurement, and $3.6\sigma$ below it after removing $\Xi_b^-\to\Lambda_b\pi^-$.} In figure~\ref{fig:b-lifetime-ratios} the penguin-like terms
give {$11$ to $44\%$} of the NLO correction of the baryon ratios.

Since the baryon matrix elements are evolved, the dependence on the coefficient scale is small. Over
$2.4\le\mu\le9.6\,\mathrm{GeV}$ the nonleptonic dimension-seven term of each baryon varies at NLO by less than
$0.04\%$ of its width, {$4$ to $17$} times less than at LO.  The errors of the baryon shifts come mainly from
$\mu_H$. An advantage of the bag model is that
$\alpha_s$ also enters its mass spectra. For bag radii of $4.6$ to $5.0\,\mathrm{GeV}^{-1}$ it is $0.52$ to $0.55$,
close to $\alpha_s(1\,\mathrm{GeV})=0.495$, so that the model applies at $\mu_H\approx1\,\mathrm{GeV}$~\cite{Cheng:2023jpz},
which we vary by $\pm0.2\,\mathrm{GeV}$.

\section{Conclusions}
\label{sec:conclusions}

We have completed the NLO coefficients of the dimension-seven spectator operators in bottom-hadron
decays. Beyond the current--current operators of our previous work~\cite{Liu:charmDim7}, we include the QCD
penguin operators, the chromomagnetic operator and the weak-vertex eye contractions. Their contributions are tiny
for charmed hadrons but important for bottom hadrons, where they are sizeable in the strange octet
coefficients. At $\mu=m_b$ they exceed the current--current NLO correction to
$C_{P_1^{s,8}}$ by a factor of about five and reverse the sign of the total NLO shift. The Pauli slope gives the coefficient $C_\sigma$ of
$P_D$, which acts like an equal shift of the octet $P_5$ coefficients of all active flavours only in forward
matrix elements, through the light-current EOM. With the two-field-strength operators the dimension-seven basis is
complete, and we give their leading coefficients for all channels. The matrix elements evolve with three flavours,
with all insertions of the one-loop eye mixing, and at NLO in the four-quark mixing at dimension six.

With the VIA matrix elements of ref.~\cite{Egner:2024lay}, the NLO dimension-seven correction,
including the change of the weak weights from LO to NLO, shifts $\tau(B^+)/\tau(B_d)$ by $-1.04\%$, three times
its experimental error, and $\tau(B_s)/\tau(B_d)$, whose LO term is helicity suppressed, by $+0.064\%$. The updated ratios,
$\tau(B^+)/\tau(B_d)=1.071^{+0.015}_{-0.017}$ and $\tau(B_s)/\tau(B_d)=1.014(7)$, lie $0.8\sigma$ below and
$1.3\sigma$ above the measurements, and their uncertainties are dominated by theory. Since VIA sets the octet
matrix elements that multiply the large penguin-like coefficients to zero, the meson result is not complete.

For the bottom baryons we also replace the dimension-six term of the reference with ours from the
evolved bag-model matrix elements, which lowers $\tau(\Xi_b^-)/\tau(\Lambda_b)$ to {$1.032(5)$} and
$\tau(\Omega_b^-)/\tau(\Lambda_b)$ to {$1.043(8)$}. The ratio $R_U$ of eq.~\eqref{eq:uspin-ratio} is one in the
U-spin limit for any matrix elements{, up to CKM-suppressed penguin-like terms}. We obtain {$R_U=0.99(2)$}, against $0.91(16)$ from the measured lifetimes
after removing $\Xi_b\to\Lambda_b\pi$, whose error comes mostly from $\tau(\Xi_b^0)$.   The NLO coefficients make the nonleptonic dimension-seven term $1.9$ times less scale dependent for
$B^+$ at fixed VIA matrix elements and {$4$ to $17$} times for the bottom baryons, whose matrix elements are
evolved.

\acknowledgments

{This work was supported in part by the National Natural Science Foundation
of China (NSFC) under Grant No.~12575096.}

\appendix
\section{Four-quark coefficients}
\label{app:coefficients}
\begin{figure}[!tbp]
\centering
\resizebox{\textwidth}{!}{%
\begin{tikzpicture}[topology,font=\fontsize{14.69}{17.6}\selectfont,
  cut/.style={draw=black!45,line width=0.65bp,dash pattern=on 1.2bp off 1.8bp}]
\begin{scope}[shift={(0,0)}]
  \draw[heavy] (-62,24) -- (-36,0);
  \draw[heavy] (36,0) -- (62,24);
  \draw[light,fermion] (-36,0) -- (-62,-24);
  \draw[light,fermion] (62,-24) -- (36,0);
  \draw[light,fermion=0.3] (-36,0) arc[start angle=180,end angle=-180,radius=8];
  \draw[gluon] (-20,0) -- (4,0);
  \draw[light,fermion=0.55] (4,0) .. controls (10,21) and (30,21) .. (36,0);
  \draw[light,fermion=0.55] (36,0) .. controls (30,-21) and (10,-21) .. (4,0);
  \draw[cut] (20,30) -- (20,-30);
  \strongvertex{-20}{0}\strongvertex{4}{0}
  \weakvertex{-36}{0}\weakvertex{36}{0}
  \node[faheavy,anchor=south] at (-62,26) {$b$};
  \node[faheavy,anchor=south] at (62,26) {$b$};
  \node[anchor=north] at (-62,-26) {$\bar q$};
  \node[anchor=north] at (62,-26) {$\bar q$};
  \node[anchor=south] at (-28,8) {$r$};
  \node[fagluon,anchor=north] at (-8,-4) {$g$};
  \node[anchor=south] at (28,16) {$r'$};
  \node[panel] at (0,-68) {(a) $\mathcal E_r$};
\end{scope}
\begin{scope}[shift={(147,0)}]
  \draw[heavy] (-50.33,19.94) -- (-21.84,0);
  \draw[heavy] (21.84,0) -- (50.33,19.94);
  \draw[light,fermion=0.5] (-21.84,0) .. controls (-11.40,20.89) and (11.40,20.89) .. (21.84,0);
  \draw[light,fermion] (50.33,-19.94) -- (21.84,0);
  \draw[light,fermion=0.45] (21.84,0) .. controls (10,-24) and (-4,-31) .. (-21.84,-31) -- (-50.33,-31);
  \draw[light,fermion=0.3] (-21.84,0) arc[start angle=90,end angle=-270,radius=8];
  \draw[gluon] (-21.84,-16) -- (-21.84,-31);
  \strongvertex{-21.84}{-16}\strongvertex{-21.84}{-31}
  \draw[cut] (4,30) -- (4,-42);
  \weakvertex{-21.84}{0}\weakvertex{21.84}{0}
  \node[faheavy,anchor=south] at (-50.33,25) {$b$};
  \node[faheavy,anchor=south] at (50.33,25) {$b$};
  \node[anchor=north] at (-50.33,-35) {$\bar u$};
  \node[anchor=north] at (50.33,-25) {$\bar u$};
  \node[anchor=south] at (-8,17) {$d'$};
  \node[anchor=west] at (-13,-8) {$r$};
  \node[fagluon,anchor=east] at (-25,-23.5) {$g$};
  \node[anchor=west] at (13,-18) {$\bar u$};
  \node[panel] at (0,-68) {(b) $\mathcal K$, cut $d'\bar u$};
\end{scope}
\begin{scope}[shift={(294,0)}]
  \draw[heavy] (-50.33,19.94) -- (-21.84,0);
  \draw[heavy] (21.84,0) -- (50.33,19.94);
  \draw[light,fermion=0.5] (-21.84,0) .. controls (-11.40,20.89) and (11.40,20.89) .. (21.84,0);
  \draw[light,fermion] (21.84,0) -- (50.33,-19.94);
  \draw[light,fermion=0.55] (-50.33,-31) -- (-21.84,-31) .. controls (-4,-31) and (10,-24) .. (21.84,0);
  \draw[light,fermion=0.3] (-21.84,0) arc[start angle=90,end angle=-270,radius=8];
  \draw[gluon] (-21.84,-16) -- (-21.84,-31);
  \strongvertex{-21.84}{-16}\strongvertex{-21.84}{-31}
  \draw[cut] (4,30) -- (4,-42);
  \weakvertex{-21.84}{0}\weakvertex{21.84}{0}
  \node[faheavy,anchor=south] at (-50.33,25) {$b$};
  \node[faheavy,anchor=south] at (50.33,25) {$b$};
  \node[anchor=north] at (-50.33,-35) {$u$};
  \node[anchor=north] at (50.33,-25) {$u$};
  \node[anchor=south] at (-8,17) {$d'$};
  \node[anchor=west] at (-13,-8) {$r$};
  \node[fagluon,anchor=east] at (-25,-23.5) {$g$};
  \node[anchor=west] at (13,-18) {$u$};
  \node[panel] at (0,-68) {(c) $\mathcal K$, cut $d'u$};
\end{scope}
\begin{scope}[shift={(441,0)}]
  \draw[heavy] (-50.33,19.94) -- (-21.84,0);
  \draw[heavy] (21.84,0) -- (50.33,19.94);
  \draw[light,fermion=0.5] (-21.84,0) .. controls (-11.40,20.89) and (11.40,20.89) .. (21.84,0);
  \draw[light,fermion] (50.33,-19.94) -- (21.84,0);
  \draw[light,fermion=0.45] (21.84,0) .. controls (10,-24) and (-4,-31) .. (-21.84,-31) -- (-50.33,-31);
  \draw[light,fermion=0.3] (-21.84,0) arc[start angle=90,end angle=-270,radius=8];
  \draw[gluon] (-21.84,-16) -- (-21.84,-31);
  \strongvertex{-21.84}{-16}\strongvertex{-21.84}{-31}
  \draw[cut] (-1,30) .. controls (-4,4) and (-6,-8) .. (-20,-8)
    .. controls (-34,-8) and (-44,-10) .. (-58,-12);
  \weakvertex{-21.84}{0}\weakvertex{21.84}{0}
  \node[faheavy,anchor=south] at (-50.33,25) {$b$};
  \node[faheavy,anchor=south] at (50.33,25) {$b$};
  \node[anchor=north] at (-50.33,-35) {$\bar u$};
  \node[anchor=north] at (50.33,-25) {$\bar u$};
  \node[anchor=south] at (8,17) {$d'$};
  \node[anchor=east] at (-29.5,-17) {$r$};
  \node[fagluon,anchor=west] at (-18.5,-23.5) {$g$};
  \node[anchor=west] at (13,-18) {$\bar u$};
  \node[panel] at (0,-68) {(d) $\mathcal K$, cut $d'r\bar r$};
\end{scope}
\path[use as bounding box] (-67.47,-80) rectangle (508.47,84);
\end{tikzpicture}%
}
\caption{Weak-eye graphs of (a) $\mathcal E_r$ and (b--d) $\mathcal K$, with the cuts dotted.}
\label{fig:eye-blocks}
\end{figure}
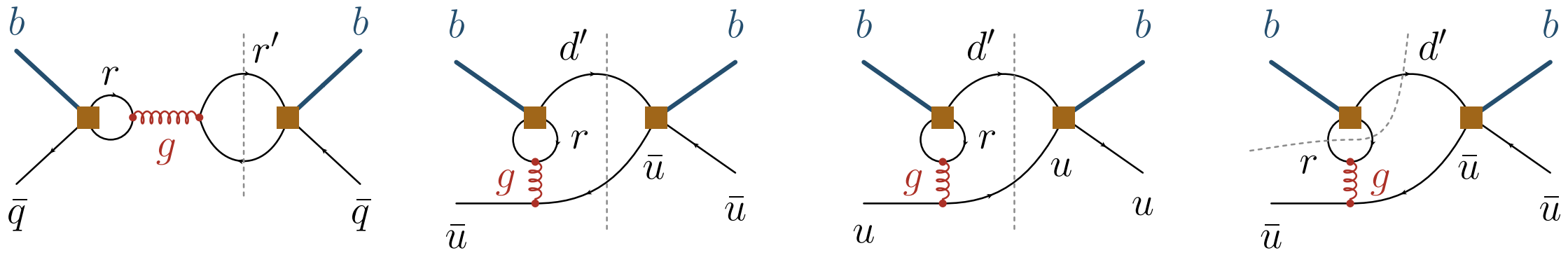

The weak eye of $W_2$ enters the penguin-like coefficients through the building blocks $\mathcal E_r$
and $\mathcal K^{i,{\rm c}}$, whose forward graphs are shown in figure~\ref{fig:eye-blocks}.
We use the abbreviation $\beta=\sqrt{1-4z}$, $L_\beta=\log[(1+\beta)/(1-\beta)]$ and $l=\log(\mu^2/M^2)$.

For retained $q=d,s$ the spectator annihilates with the bottom quark, and the gluon from the $r\bar r$ eye
of $W_2^{rrq}$, $r=u,c$, produces the cut pair $r'\bar r'$ of the tree vertex, as in figure~\ref{fig:eye-blocks}a.
At zero spectator
momentum the gluon carries $g^2=M^2$, and to first order in the spectator momentum we take the shorthand
\begin{equation}
 \mathcal E_r=\operatorname{Re}\mathcal E_r(M^2),\qquad
 \mathcal E'_r=M^2\operatorname{Re}\frac{d\mathcal E_r(g^2)}{dg^2}\bigg|_{g^2=M^2},
 \label{bottom:eyeshort}
\end{equation}
which are explicitly 
\begin{eqnarray}
 \mathcal E_c &=& -\frac89-\frac43l-\frac{16}{3}z+\frac43\log z+\frac43(1+2z)\beta L_\beta, \label{bottom:eyeform} \\
 \mathcal E'_c &=& \frac43(1+6z)+\frac{16z^2}{\beta}L_\beta, \qquad  \mathcal E_u  =  -\frac89-\frac43l,\qquad \mathcal E'_u=\frac43.  \nonumber
\end{eqnarray}

For retained $u$ the weak eye has the three cuts of figures~\ref{fig:eye-blocks}b--d. Summed over $d'=d,s$ with
CKM unitarity it enters through
\begin{equation}
 \mathcal K^{i,{\rm c}}=2\as c_2\frac{|V_{ub}|^2}{|V_{cb}|^2}\sum_{n=1,2}c_n\Bigl[\bigl(|V_{ud}|^2+|V_{us}|^2\bigr)K_{u,n}^{i,{\rm c}}
 -|V_{cb}|^2K_{c,n}^{i,{\rm c}}\Bigr],
 \label{bottom:eyesu}
\end{equation}
where $K_{r,n}^{i,{\rm c}}$, the sum of the three cuts, is the coefficient of $P_i^{u,{\rm c}}$ for loop flavour $r$
and tree vertex $W_n^{uud'}$.
For both loops, $K_{r,2}^{2,8}=0$. For the massless loop the other functions are
\begin{eqnarray}
 K_{u,1}^{1,1} &=& -\frac{64}{27}l-\frac{56}{27},\qquad K_{u,1}^{2,1}=\frac{8}{27},\qquad
 K_{u,1}^{3,1}=\frac{8}{27}l+\frac{28}{27},\qquad K_{u,1}^{4,1}=\frac49l+\frac{38}{27}, \nonumber \\
 K_{u,1}^{5,1} &=& \frac29,\qquad K_{u,1}^{1,8}=\frac{16}{9}l+\frac{14}{9},\qquad
 K_{u,1}^{2,8}=-\frac29,\qquad K_{u,1}^{3,8}=-\frac29l-\frac79, \nonumber \\
 K_{u,1}^{4,8} &=& -\frac13l-\frac{19}{18},\qquad K_{u,1}^{5,8}=-\frac23, \label{bottom:eyeumassless} \\
 K_{u,2}^{1,1} &=& -\frac{16}{9}l-\frac83,\qquad K_{u,2}^{2,1}=\frac89,\qquad K_{u,2}^{3,1}=-\frac49l+\frac29,\qquad
 K_{u,2}^{4,1}=\frac43, \nonumber \\
 K_{u,2}^{5,1} &=& -\frac29,\qquad K_{u,2}^{1,8}=-4l-\frac83,\qquad K_{u,2}^{3,8}=K_{u,2}^{4,8}=l+\frac{13}{6},\qquad
 K_{u,2}^{5,8}=-\frac{11}{6}. \nonumber
\end{eqnarray}
For the charm loop with $n=1$ the colour-singlet functions are
\begin{eqnarray}
 K_{c,1}^{1,1} &=& \frac{4}{135z}\big[80z(1-l+\log z+L_\beta)+(40z^4-120z^3)L_\beta \nonumber \\
  && {}+(20z^3+178z^2-164z-7)\beta+7\big], \nonumber \\
 K_{c,1}^{2,1} &=& \frac{4}{135z}\big[120z^3(z-1)L_\beta+(60z^3+14z^2+8z-1)\beta+1\big], \label{bottom:eyeucharm11} \\
 K_{c,1}^{3,1} &=& \frac{4}{135z}\big[-10z(1-l+\log z+L_\beta)+(40z^4+60z^3)L_\beta \nonumber \\
  && {}+(20z^3-116z^2+43z-1)\beta+1\big], \nonumber \\
 K_{c,1}^{4,1} &=& \frac{2}{135z}\big[-30z(1-l+\log z+L_\beta)+300z^3L_\beta-(362z^2-121z+2)\beta+2\big], \nonumber \\
 K_{c,1}^{5,1} &=& (16z^4-64z^3/3+16z^2)L_\beta+(8z^3-28z^2/3-44z/9+2/9)\beta, \nonumber
\end{eqnarray}
and the colour-octet ones are
\begin{eqnarray}
 K_{c,1}^{i,8} &=& -\frac34K_{c,1}^{i,1},\qquad i=1,\ldots,4, \label{bottom:eyeucharm18} \\
 K_{c,1}^{5,8} &=& \frac{1}{30z}\big[(120z^4-240z^3)L_\beta+(60z^3+146z^2-18z+1)\beta-1\big]. \nonumber
\end{eqnarray}
With $n=2$ the colour-singlet functions are
\begin{eqnarray}
 K_{c,2}^{1,1} &=& \frac{4}{45z}\big[20z(1-l+\log z+L_\beta)+(40z^4-120z^3)L_\beta \nonumber \\
  && {}+(20z^3+114z^2-52z-1)\beta+1\big], \nonumber \\
 K_{c,2}^{2,1} &=& \frac{4}{45z}\big[120z^3(z-1)L_\beta+(60z^3+14z^2+8z-1)\beta+1\big], \label{bottom:eyeucharm21} \\
 K_{c,2}^{3,1} &=& \frac{2}{45z}\big[10z(1-l+\log z+L_\beta)+(80z^4-60z^3)L_\beta \nonumber \\
  && {}+(40z^3-2z^2-9z-2)\beta+2\big], \nonumber \\
 K_{c,2}^{4,1} &=& \frac{4}{45z}\big[60z^3L_\beta-(66z^2-13z+1)\beta+1\big], \nonumber \\
 K_{c,2}^{5,1} &=& \frac{2}{135z}\big[(360z^5-360z^4+120z^3)L_\beta \nonumber \\
  && {}+(180z^4-150z^3+36z^2-13z+1)\beta-1\big], \nonumber
\end{eqnarray}
and the colour-octet ones are
\begin{eqnarray}
 K_{c,2}^{1,8} &=& 4(1-l+\log z+L_\beta)+\frac{64z-112}{15}\beta+\frac{2(1-\beta)}{5z}, \nonumber \\
 K_{c,2}^{3,8} &=& K_{c,2}^{4,8}=-(1-l+\log z+L_\beta)+6z^2L_\beta-\frac{46z-19}{6}\beta, \label{bottom:eyeucharm28} \\
 K_{c,2}^{5,8} &=& \frac{1}{90z}\big[(-360z^5+1440z^4-2280z^3)L_\beta \nonumber \\
  && {}+(-180z^4+690z^3+1278z^2-149z+8)\beta-8\big]. \nonumber
\end{eqnarray}

\subsection{Penguin-like coefficients}
\label{app:bottomkernels}
We list the penguin-like shifts $\Delta C_{P_i^{q,{\rm c}}}$ of the dimension-seven coefficients
$\boldsymbol C_7^q$ in eq.~\eqref{eq:width}. Each is the sum of the tree interference of $W_{1,2}$ with
$W_{3,\ldots,6,8G}$ and the weak eye. For retained $u$ the gluon of the weak eye and of the dipole attaches
to all four quark lines of $b\to u\bar ud'$, and the dipole includes the real-gluon cut.
The connected coefficients follow from the kernels of our previous work, summed over the eight channels
$b\to r\bar r'd'$, with $r,r'=u,c$, $d'=d,s$ and the CKM factors $|V_{rb}V_{r'd'}^*|^2/|V_{cb}|^2$.
For two current--current insertions the three weak rows carry the weights
$(\omega_{22},\omega_{12},\omega_{11})=(c_2^2,c_1c_2,c_1^2)$, the mixed row with both orderings.
The connected kernels of $P_{3,4}^{q,{\rm c}}$ for retained $q$ in $b\to c\bar r'q$ are not printed in
our previous work and are given in appendix~\ref{app:p34}.

In the shifts for retained $q$, $h_i$ stands for $h_i(z_{r'},z_{r'})$ with $z_u=0$ and $z_c=z$. The cut pair has
equal masses because the tree penguin of figure~\ref{fig:penguin-topologies}a, the dipole and the eye of figure~\ref{fig:eye-blocks}a produce a quark and an antiquark of
the same flavour. These are the
phase-space factors of the LO coefficients of $P_i$ given by 
\begin{equation}
 h_1(x,x)=\frac{1-2x-2x^2}{\sqrt{1-4x}},\qquad h_2(x,x)=\frac{2x^2}{\sqrt{1-4x}},\qquad h_3(x,x)=\sqrt{1-4x}\,(1+2x).
 \label{bottom:conventions}
\end{equation}

The CKM factors of the shifts, normalized to the $|V_{cb}|^2$ of eq.~\eqref{eq:width}, are
\begin{equation}
 \lambda^q_{rr'}=\frac{\operatorname{Re}(V_{rb}V_{rq}^*V_{r'b}^*V_{r'q})}{|V_{cb}|^2},\qquad
 \lambda^u_t=\frac{|V_{ub}V_{tb}|^2}{|V_{cb}|^2}=-\sum_{d'=d,s}\lambda^{d'}_{tu}.
 \label{bottom:ckm}
\end{equation}
For retained $q=d,s$ the colour-singlet shifts are
\begin{eqnarray}
 \Delta C_{P_1^{q,1}} &=& -4\sum_{r'}\lambda^q_{tr'}\Bigl(c_1+\frac{c_2}{3}\Bigr)
 \bigl[h_1(3c_3+c_4)+3h_2(3c_5+c_6)\bigr], \nonumber \\
 \Delta C_{P_2^{q,1}} &=& -12\sum_{r'}\lambda^q_{tr'}\Bigl(c_1+\frac{c_2}{3}\Bigr)h_2(3c_3+c_4), \nonumber \\
 \Delta C_{P_3^{q,1}} &=& 2\sum_{r'}\lambda^q_{tr'}\Bigl(c_1+\frac{c_2}{3}\Bigr)h_3(3c_3+c_4), \nonumber \\
 \Delta C_{P_4^{q,1}} &=& 0, \label{bottom:transition} \\
 \Delta C_{P_5^{q,1}} &=& \frac{16}{9}\as c_2c_{8G}^{(0)}\sum_{r'}\lambda^q_{tr'}h_3, \nonumber
\end{eqnarray}
and the colour-octet ones are
\begin{eqnarray}
 \Delta C_{P_1^{q,8}} &=& \sum_{r'}\Bigl\{-8c_2\lambda^q_{tr'}\bigl[h_1c_4+3h_2\bigl(c_6+2\as c_{8G}^{(0)}\bigr)\bigr] \nonumber \\
 && {}+2\as c_2^2\sum_r\lambda^q_{rr'}\bigl[(h_1+3h_2)\mathcal E_r+h_3\mathcal E'_r\bigr]\Bigr\}, \nonumber \\
 \Delta C_{P_2^{q,8}} &=& \sum_{r'}\Bigl\{-24c_2\lambda^q_{tr'}h_2\bigl(c_4+\as c_{8G}^{(0)}\bigr) +\as c_2^2\sum_r\lambda^q_{rr'}\bigl(6h_2\mathcal E_r+h_3\mathcal E'_r\bigr)\Bigr\}, \nonumber \\
 \Delta C_{P_3^{q,8}} &=& \sum_{r'}h_3\Bigl\{4c_2\lambda^q_{tr'}\bigl(c_4-\as c_{8G}^{(0)}\bigr)  -\as c_2^2\sum_r\lambda^q_{rr'}\mathcal E_r\Bigr\}, \nonumber \\
 \Delta C_{P_4^{q,8}} &=& -8\as c_2c_{8G}^{(0)}\sum_{r'}\lambda^q_{tr'}h_3, \label{bottom:transition8} \\
 \Delta C_{P_5^{q,8}} &=& -\frac43\as c_2c_{8G}^{(0)}\sum_{r'}\lambda^q_{tr'}h_3, \nonumber
\end{eqnarray}
with sums over $r,r'=u,c$.

For retained $u$ the colour-singlet shifts are
\begin{eqnarray}
 \Delta C_{P_1^{u,1}} &=& 2\lambda^u_t\Bigl[\Bigl(\frac83c_1+8c_2\Bigr)c_3+8(c_1+c_2)c_4\Bigr]+\mathcal K^{1,1},\qquad
 \Delta C_{P_2^{u,1}}=\mathcal K^{2,1}, \nonumber \\
 \Delta C_{P_3^{u,1}} &=& 2\lambda^u_t\Bigl[4c_2c_6-\Bigl(\frac{c_1}{3}+c_2\Bigr)(c_3+3c_4)
 +\as c_{8G}^{(0)}\Bigl(\frac{16}{3}c_1+4c_2\Bigr)\Bigr]+\mathcal K^{3,1}, \nonumber \\
 \Delta C_{P_4^{u,1}} &=& -\lambda^u_t\Bigl[(c_1+3c_2)c_5+(3c_1+c_2)c_6
 -\as c_{8G}^{(0)}\Bigl(\frac{40}{3}c_1+16c_2\Bigr)\Bigr]+\mathcal K^{4,1}, \nonumber \\
 \Delta C_{P_5^{u,1}} &=& -2\lambda^u_t\as c_{8G}^{(0)}\Bigl(\frac{16}{9}c_2-\frac83c_1\Bigr)+\mathcal K^{5,1}, \label{bottom:pair} 
\end{eqnarray}
and the colour-octet ones are
\begin{eqnarray}
 \Delta C_{P_1^{u,8}} &=& 2\lambda^u_t(16c_1c_3+12c_2c_4)+\mathcal K^{1,8},\qquad
 \Delta C_{P_2^{u,8}}=\mathcal K^{2,8}, \nonumber \\
 \Delta C_{P_3^{u,8}} &=& -2\lambda^u_t\bigl[2c_1c_3+3c_2c_6-\as c_{8G}^{(0)}(9c_2-4c_1)\bigr]+\mathcal K^{3,8}, \label{bottom:pair8} \\
 \Delta C_{P_4^{u,8}} &=& -2\lambda^u_t\bigl[3(c_1c_5+c_2c_6)-\as c_{8G}^{(0)}(9c_2-5c_1)\bigr]+\mathcal K^{4,8}, \nonumber \\
 \Delta C_{P_5^{u,8}} &=& -2\lambda^u_t\as c_{8G}^{(0)}\Bigl(6c_1+\frac{50}{3}c_2\Bigr)+\mathcal K^{5,8}. \nonumber
\end{eqnarray}

\subsection{Connected coefficients of \texorpdfstring{$P_{3,4}$}{P3, P4}}
\label{app:p34}
For retained $q=d,s$ the channels $b\to c\bar uq$ and $b\to c\bar cq$ have the cuts $c\bar u$ and $c\bar c$, with the
squared cut masses $(z,0)$ and $(z,z)$, and $h_3(z,0)=(1-z)^2(1+2z)$. As in our previous work, we write the connected coefficient of
$P_i^{q,{\rm c}}$ in the weak row $w$ for the cut $c\bar r'$, $r'=u,c$, as
$C_{P_i,w}^{q\mid c\bar r',{\rm c}}=C_{P_i,w}^{q\mid c\bar r',{\rm c},(0)}+\as C_{P_i,w}^{q\mid c\bar r',{\rm c},(1)}$,
without the weak weight $\omega_w$ and the CKM factor. With vectors over the rows $(22,12,11)$ the LO
coefficients are
\begin{eqnarray}
 \boldsymbol C_{P_3}^{q\mid c\bar r',1,(0)} &=& -h_3(z,z_{r'})\Bigl(\frac13,2,3\Bigr),\qquad
 \boldsymbol C_{P_3}^{q\mid c\bar r',8,(0)}=-h_3(z,z_{r'})(2,0,0), \nonumber \\
 \boldsymbol C_{P_4}^{q\mid c\bar r',1,(0)} &=& \boldsymbol C_{P_4}^{q\mid c\bar r',8,(0)}=0,
 \label{p34:lo}
\end{eqnarray}
with $z_u=0$ and $z_c=z$. For $c\bar u$  
with $\mathcal L(z)=2\operatorname{Li}_2(z)+\log z\log(1-z)$, we have 
\begingroup
\small
\allowdisplaybreaks
\begin{eqnarray}
 C_{P_3,22}^{q\mid c\bar u,1,(1)} &=& -\frac{4 \left(1-z\right) \left(70 z^{2} - 29 z - 29\right)}{27}\,l-\frac{16 \left(2 z^{3} - 5 z^{2} + 4 z + 3\right)}{9}\,\mathcal L(z) \nonumber \\
  && {}+\frac{4 z \left(18 z^{3} - 161 z^{2} + 249 z - 36\right)}{27}\,\log z \nonumber \\
  && {}+\frac{8 \left(1-z\right) \left(9 z^{5} - 34 z^{4} + 29 z^{3} + 17 z^{2} + 3\right)}{27 z^{2}}\,\log(1-z)-\frac{64 z \left(z^{2} - z - 1\right)}{27}\,\pi^2 \nonumber \\
  && {}-\frac{\left(1-z\right) \left(1315 z^{3} + 229 z^{2} + 331 z - 72\right)}{81 z}, \nonumber \\
 C_{P_3,12}^{q\mid c\bar u,1,(1)} &=& 24 \left(1-z\right)^{2} \left(2 z + 1\right)\,l-\frac{64 \left(z^{3} - 2 z^{2} + z + 1\right)}{3}\,\mathcal L(z) \nonumber \\
  && {}+\frac{8 z \left(6 z^{3} - 35 z^{2} + 48 z - 8\right)}{3}\,\log z \nonumber \\
  && {}+\frac{8 \left(1-z\right) \left(6 z^{5} - 17 z^{4} + 14 z^{3} + 4 z^{2} + 1\right)}{3 z^{2}}\,\log(1-z)-\frac{64 z \left(z^{2} - z - 1\right)}{9}\,\pi^2 \nonumber \\
  && {}-\frac{4 \left(1-z\right) \left(62 z^{3} - 17 z^{2} - 9 z - 2\right)}{3 z}, \nonumber \\
 C_{P_3,11}^{q\mid c\bar u,1,(1)} &=& 12 \left(1-z\right)^{2} \left(2 z + 1\right)\,l-16 \left(1-z\right)^{2} \left(2 z + 1\right)\,\mathcal L(z) \nonumber \\
  && {}+8 z \left(3 z^{3} - 16 z^{2} + 17 z - 2\right)\,\log z \nonumber \\
  && {}-8 \left(1-z\right)^{2} \left(3 z^{2} - 10 z - 2\right)\,\log(1-z)+2 \left(1-z\right) \left(14 z^{2} - 9 z + 3\right), \label{p34:sd-3-1}
\end{eqnarray}
\begin{eqnarray}
 C_{P_3,22}^{q\mid c\bar u,8,(1)} &=& \frac{4 \left(1-z\right) \left(49 z^{2} - 23 z - 23\right)}{9}\,l+\frac{8 \left(10 z^{3} - 7 z^{2} - 16 z - 3\right)}{3}\,\mathcal L(z) \nonumber \\
  && {}-\frac{2 z \left(9 z^{3} + 41 z^{2} - 348 z + 36\right)}{9}\,\log z \nonumber \\
  && {}-\frac{2 \left(1-z\right) \left(9 z^{5} + 272 z^{4} - 259 z^{3} - 217 z^{2} + 3\right)}{9 z^{2}}\,\log(1-z) \nonumber \\
  && {}-\frac{4 \left(14 z^{3} - 5 z^{2} - 32 z - 9\right)}{9}\,\pi^2+\frac{\left(1-z\right) \left(11827 z^{3} - 15503 z^{2} - 7571 z - 72\right)}{108 z}, \nonumber \\
 C_{P_3,12}^{q\mid c\bar u,8,(1)} &=& -\frac{4 \left(1-z\right) \left(8 z^{2} - z - 1\right)}{3}\,l+8 \left(z^{2} - 2 z - 1\right)\,\mathcal L(z)-\frac{2 z \left(56 z^{2} - 105 z + 12\right)}{3}\,\log z \nonumber \\
  && {}-\frac{2 \left(1-z\right) \left(17 z^{4} - 16 z^{3} - 22 z^{2} - 3\right)}{3 z^{2}}\,\log(1-z)-\frac{16 z \left(z^{2} - z - 1\right)}{3}\,\pi^2 \nonumber \\
  && {}-\frac{\left(1-z\right) \left(199 z^{3} + 535 z^{2} + 493 z - 36\right)}{18 z}, \nonumber \\
 C_{P_3,11}^{q\mid c\bar u,8,(1)} &=& 4 \left(1-z\right) \left(5 z^{2} - 4 z - 4\right)\,l-\left(47 z - 63\right) z^{2}\,\log z \nonumber \\
  && {}+22 \left(1-z\right)^{2} \left(2 z + 1\right)\,\log(1-z)+\frac{\left(1-z\right) \left(1169 z^{2} - 1003 z - 601\right)}{12}, \label{p34:sd-3-8}
\end{eqnarray}
\begin{eqnarray}
 C_{P_4,22}^{q\mid c\bar u,1,(1)} &=& -\frac{16 \left(1-z\right) \left(z + 1\right)}{3}\,l-\frac{32 z}{9}\,\mathcal L(z)-\frac{4 \left(4 z - 7\right) z^{2}}{9}\,\log z \nonumber \\
  && {}-\frac{8 \left(1-z\right) \left(2 z^{4} - 4 z^{3} - 8 z^{2} + 3 z - 1\right)}{9 z^{2}}\,\log(1-z)+\frac{32 z}{27}\,\pi^2 \nonumber \\
  && {}-\frac{2 \left(1-z\right) \left(66 z^{3} + 79 z^{2} + 253 z - 12\right)}{27 z}, \nonumber \\
 C_{P_4,12}^{q\mid c\bar u,1,(1)} &=& -\frac{32 z}{3}\,\mathcal L(z)-\frac{8 z^{2}}{3}\,\log z+\frac{8 \left(1-z\right) \left(z^{3} + 5 z^{2} - 3 z + 1\right)}{3 z^{2}}\,\log(1-z)+\frac{32 z}{9}\,\pi^2 \nonumber \\
  && {}-\frac{2 \left(1-z\right) \left(14 z^{3} - 29 z^{2} + 55 z - 4\right)}{3 z}, \nonumber \\
 C_{P_4,11}^{q\mid c\bar u,1,(1)} &=& 7 \left(1-z\right)^{2} \left(2 z + 1\right), \label{p34:sd-4-1}
\end{eqnarray}
\begin{eqnarray}
 C_{P_4,22}^{q\mid c\bar u,8,(1)} &=& -8 \left(1-z\right) \left(z + 1\right)\,l-\frac{64 z}{3}\,\mathcal L(z)+\frac{2 \left(2 z + 1\right) z^{2}}{3}\,\log z \nonumber \\
  && {}+\frac{2 \left(1-z\right) \left(2 z^{4} + 32 z^{3} + 28 z^{2} + 3 z - 1\right)}{3 z^{2}}\,\log(1-z)+\frac{64 z}{9}\,\pi^2 \nonumber \\
  && {}-\frac{\left(1-z\right) \left(30 z^{3} + 505 z^{2} + 175 z + 6\right)}{9 z}, \nonumber \\
 C_{P_4,12}^{q\mid c\bar u,8,(1)} &=& -24 \left(1-z\right) \left(z + 1\right)\,l-8 z\,\mathcal L(z)-8 \left(z - 2\right) z^{2}\,\log z \nonumber \\
  && {}-\frac{2 \left(1-z\right) \left(4 z^{4} - 7 z^{3} - 11 z^{2} + 3 z - 1\right)}{z^{2}}\,\log(1-z)+\frac{8 z}{3}\,\pi^2 \nonumber \\
  && {}-\frac{\left(1-z\right) \left(90 z^{3} + 245 z^{2} + 341 z - 12\right)}{6 z}, \nonumber \\
 C_{P_4,11}^{q\mid c\bar u,8,(1)} &=& -36 \left(1-z\right) \left(z + 1\right)\,l-3 \left(4 z - 9\right) z^{2}\,\log z \nonumber \\
  && {}-6 \left(1-z\right) \left(2 z^{2} - 3 z - 3\right)\,\log(1-z)-\frac{\left(1-z\right) \left(90 z^{2} + 311 z + 155\right)}{4}. \label{p34:sd-4-8}
\end{eqnarray}
\endgroup
For $c\bar c$ we use the functions of 
\begin{eqnarray}
 \Phi(z) &=& 3\log\frac{z}{\beta^2}\,L_\beta-6\Bigl[\operatorname{Li}_2\Bigl(-\frac{2\beta}{1-\beta}\Bigr)-\operatorname{Li}_2\Bigl(\frac{2\beta}{1+\beta}\Bigr)\Bigr] \nonumber \\
 && {}+4\Bigl[\operatorname{Li}_2\Bigl(\frac{1-\beta}{2}\Bigr)-\operatorname{Li}_2\Bigl(\frac{1+\beta}{2}\Bigr)\Bigr] \label{p34:dilogs} \\
 && {}-2\Bigl[\operatorname{Re}\operatorname{Li}_2\Bigl(\frac{1+\beta}{2\beta}\Bigr)-\operatorname{Li}_2\Bigl(-\frac{1-\beta}{2\beta}\Bigr)\Bigr]-\pi^2, \nonumber \\
 \Psi(z) &=& 4L_\beta\log\beta-3L_\beta^2+6\Bigl[\operatorname{Li}_2\Bigl(-\frac{2\beta}{1-\beta}\Bigr)-\operatorname{Li}_2\Bigl(\frac{2\beta}{1+\beta}\Bigr)\Bigr] \nonumber \\
 && {}-4\Bigl[\operatorname{Li}_2\Bigl(\frac{1-\beta}{2}\Bigr)-\operatorname{Li}_2\Bigl(\frac{1+\beta}{2}\Bigr)\Bigr]-4\Bigl[\operatorname{Re}\operatorname{Li}_2\Bigl(\frac{(1+\beta)^2}{(1-\beta)^2}\Bigr) \nonumber \\
 && {}-\operatorname{Re}\operatorname{Li}_2\Bigl(\frac{1+\beta}{1-\beta}\Bigr)\Bigr]. \nonumber
\end{eqnarray}
The NLO coefficients are
\begingroup
\small
\allowdisplaybreaks
\begin{eqnarray}
 C_{P_3,22}^{q\mid c\bar c,1,(1)} &=& -\frac{4 \left(256 z^{2} + 58 z - 29\right)}{27 \beta}\,l-\frac{8 \left(2 z - 1\right) \left(2 z + 1\right)}{9}\,\Phi(z)-\frac{16 z}{9}\,\Psi(z) \nonumber \\
  && {}-\frac{2 \beta \left(376 z^{3} + 200 z^{2} - 6 z - 9\right)}{27 z^{2}}\,\log z+\frac{8 \beta \left(92 z^{2} + 94 z - 15\right)}{27 z}\,\log\beta \nonumber \\
  && {}-\frac{2 \left(240 z^{5} - 360 z^{4} - 24 z^{3} + 230 z^{2} + 12 z - 9\right)}{27 z^{2}}\,L_\beta \nonumber \\
  && {}+\frac{2880 z^{4} - 5326 z^{3} + 4250 z^{2} - 1285 z + 108}{81 \beta z}, \nonumber \\
 C_{P_3,12}^{q\mid c\bar c,1,(1)} &=& 24 \beta \left(2 z + 1\right)\,l-\frac{16 \left(2 z - 1\right) \left(2 z + 1\right)}{3}\,\Phi(z)-\frac{16 z}{3}\,\Psi(z) \nonumber \\
  && {}-\frac{2 \beta \left(4 z + 1\right) \left(36 z^{2} + 10 z - 3\right)}{3 z^{2}}\,\log z+\frac{8 \beta \left(32 z^{2} + 32 z - 5\right)}{3 z}\,\log\beta \nonumber \\
  && {}-\frac{2 \left(168 z^{5} - 172 z^{4} - 24 z^{3} + 86 z^{2} + 4 z - 3\right)}{3 z^{2}}\,L_\beta \nonumber \\
  && {}-\frac{2 \beta \left(84 z^{3} - 140 z^{2} + 11 z - 6\right)}{3 z}, \nonumber \\
 C_{P_3,11}^{q\mid c\bar c,1,(1)} &=& 12 \beta \left(2 z + 1\right)\,l-8 \left(2 z - 1\right) \left(2 z + 1\right)\,\Phi(z)-48 \beta \left(2 z + 1\right)\,\log z \nonumber \\
  && {}+64 \beta \left(2 z + 1\right)\,\log\beta-16 \left(12 z^{3} - 7 z^{2} - 2 z + 3\right)\,L_\beta \nonumber \\
  && {}-6 \beta \left(2 z + 1\right) \left(8 z - 1\right), \label{p34:ss-3-1}
\end{eqnarray}
\begin{eqnarray}
 C_{P_3,22}^{q\mid c\bar c,8,(1)} &=& \frac{4 \left(190 z^{2} + 46 z - 23\right)}{9 \beta}\,l+\frac{2 \left(2 z - 1\right) \left(2 z + 1\right)}{3}\,\Phi(z)-\frac{32 z + 9}{3}\,\Psi(z) \nonumber \\
  && {}-\frac{\beta \left(1180 z^{3} + 746 z^{2} - 132 z - 9\right)}{9 z^{2}}\,\log z+\frac{16 \beta \left(119 z^{2} + 94 z - 15\right)}{9 z}\,\log\beta \nonumber \\
  && {}-\frac{1104 z^{5} - 1980 z^{4} + 12 z^{3} + 1028 z^{2} - 114 z - 9}{9 z^{2}}\,L_\beta \nonumber \\
  && {}+\frac{26496 z^{4} + 49642 z^{3} + 24406 z^{2} - 10667 z + 216}{108 \beta z}, \nonumber \\
 C_{P_3,12}^{q\mid c\bar c,8,(1)} &=& -\frac{4 \left(20 z^{2} + 2 z - 1\right)}{3 \beta}\,l-4 z\,\Psi(z)-\frac{\beta \left(320 z^{3} + 172 z^{2} - 6 z - 9\right)}{6 z^{2}}\,\log z \nonumber \\
  && {}+\frac{2 \beta \left(88 z^{2} + 92 z - 15\right)}{3 z}\,\log\beta \nonumber \\
  && {}+\frac{24 z^{5} + 204 z^{4} - 24 z^{3} - 202 z^{2} - 12 z + 9}{6 z^{2}}\,L_\beta \nonumber \\
  && {}-\frac{72 z^{4} - 235 z^{3} - 1297 z^{2} + 485 z - 27}{9 \beta z}, \nonumber \\
 C_{P_3,11}^{q\mid c\bar c,8,(1)} &=& \frac{8 \left(13 z^{2} + 4 z - 2\right)}{\beta}\,l-22 \beta \left(2 z + 1\right)\,\log z \nonumber \\
  && {}+44 \beta \left(2 z + 1\right)\,\log\beta-2 \left(6 z^{3} - 3 z^{2} + 11\right)\,L_\beta \nonumber \\
  && {}+\frac{288 z^{3} + 6698 z^{2} + 398 z - 601}{12 \beta}, \label{p34:ss-3-8}
\end{eqnarray}
\begin{eqnarray}
 C_{P_4,22}^{q\mid c\bar c,1,(1)} &=& \frac{16 \left(4 z^{2} + 2 z - 1\right)}{3 \beta}\,l-\frac{16 z}{9}\,\Psi(z) \nonumber \\
  && {}+\frac{4 \left(32 z^{4} + 140 z^{3} - 62 z^{2} + 2 z + 1\right)}{9 \beta z^{2}}\,\log z \nonumber \\
  && {}-\frac{16 \left(16 z^{3} + 62 z^{2} - 33 z + 4\right)}{9 \beta z}\,\log\beta \nonumber \\
  && {}+\frac{4 \left(6 z^{4} + 48 z^{3} - 52 z^{2} + 4 z + 1\right)}{9 z^{2}}\,L_\beta \nonumber \\
  && {}+\frac{2 \left(592 z^{3} + 1022 z^{2} - 373 z + 12\right)}{27 \beta z}, \nonumber \\
 C_{P_4,12}^{q\mid c\bar c,1,(1)} &=& -\frac{16 z}{3}\,\Psi(z)-\frac{4 \beta \left(32 z^{2} - 6 z - 1\right)}{3 z^{2}}\,\log z+\frac{32 \beta \left(7 z - 2\right)}{3 z}\,\log\beta \nonumber \\
  && {}+\frac{4 \left(4 z^{4} + 48 z^{3} - 46 z^{2} + 4 z + 1\right)}{3 z^{2}}\,L_\beta+\frac{2 \beta \left(18 z^{2} - 79 z + 4\right)}{3 z}, \nonumber \\
 C_{P_4,11}^{q\mid c\bar c,1,(1)} &=& 7 \beta \left(2 z + 1\right), \label{p34:ss-4-1}
\end{eqnarray}
\begin{eqnarray}
 C_{P_4,22}^{q\mid c\bar c,8,(1)} &=& \frac{8 \left(4 z^{2} + 2 z - 1\right)}{\beta}\,l-\frac{14 z}{3}\,\Psi(z) \nonumber \\
  && {}+\frac{112 z^{4} + 1084 z^{3} - 694 z^{2} + 106 z - 1}{3 \beta z^{2}}\,\log z \nonumber \\
  && {}-\frac{4 \left(56 z^{3} + 406 z^{2} - 237 z + 32\right)}{3 \beta z}\,\log\beta \nonumber \\
  && {}+\frac{120 z^{4} + 312 z^{3} - 488 z^{2} + 104 z - 1}{3 z^{2}}\,L_\beta+\frac{892 z^{3} + 1118 z^{2} - 331 z - 6}{9 \beta z}, \nonumber \\
 C_{P_4,12}^{q\mid c\bar c,8,(1)} &=& \frac{24 \left(4 z^{2} + 2 z - 1\right)}{\beta}\,l-4 z\,\Psi(z)+\frac{64 z^{4} + 152 z^{3} - 68 z^{2} + 2 z + 1}{\beta z^{2}}\,\log z \nonumber \\
  && {}-\frac{16 \left(8 z^{3} + 17 z^{2} - 9 z + 1\right)}{\beta z}\,\log\beta+\frac{8 z^{4} + 48 z^{3} - 58 z^{2} + 4 z + 1}{z^{2}}\,L_\beta \nonumber \\
  && {}+\frac{1400 z^{3} + 1042 z^{2} - 461 z + 12}{6 \beta z}, \nonumber \\
 C_{P_4,11}^{q\mid c\bar c,8,(1)} &=& \frac{36 \left(4 z^{2} + 2 z - 1\right)}{\beta}\,l+\frac{6 \left(16 z^{2} + 6 z - 3\right)}{\beta}\,\log z \nonumber \\
  && {}-\frac{12 \left(16 z^{2} + 6 z - 3\right)}{\beta}\,\log\beta+6 \left(z^{2} - 3\right)\,L_\beta \nonumber \\
  && {}+\frac{1448 z^{2} - 2 z - 155}{4 \beta}. \label{p34:ss-4-8}
\end{eqnarray}
\endgroup

\section{Two-quark coefficients}
\label{app:two-quark}
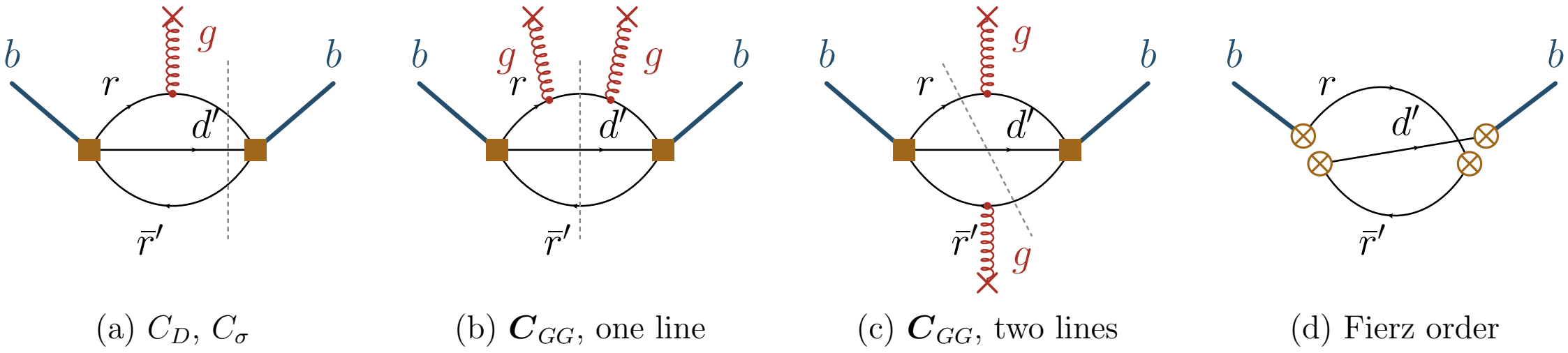
\begin{figure}[!htbp]
\centering
\resizebox{\textwidth}{!}{%
\begin{tikzpicture}[topology,font=\fontsize{14.69}{17.6}\selectfont,
  cut/.style={draw=black!45,line width=0.65bp,dash pattern=on 1.2bp off 1.8bp}]
\newcommand{\currentvertex}[2]{\filldraw[draw=favertex,fill=white,line width=0.8bp] (#1,#2) circle (4.2bp);
  \draw[favertex,line width=0.8bp] (#1-2.97,#2-2.97) -- (#1+2.97,#2+2.97) (#1-2.97,#2+2.97) -- (#1+2.97,#2-2.97);}
\begin{scope}[shift={(0,0)}]
  \draw[heavy] (-58,24) -- (-30,0);
  \draw[heavy] (30,0) -- (58,24);
  \draw[light,fermion=0.3] (-30,0) .. controls (-15,27) and (15,27) .. (30,0);
  \draw[light,fermion=0.65] (-30,0) -- (30,0);
  \draw[light,fermion=0.54] (30,0) .. controls (15,-27) and (-15,-27) .. (-30,0);
  \draw[cut] (20,32) -- (20,-32);
  \weakvertex{-30}{0}\weakvertex{30}{0}
  \node[faheavy,anchor=south] at (-58,26) {$b$};
  \node[faheavy,anchor=south] at (58,26) {$b$};
  \node[anchor=east] at (-15,23) {$r$};
  \node[anchor=south] at (12,0.5) {$d'$};
  \node[anchor=north] at (-8,-23) {$\bar r'$};
  \draw[gluon] (0,20.25) -- (0,48);
  \strongvertex{0}{20.25}\bgfield{0}{48}
  \node[fagluon,anchor=west] at (5,40) {$g$};
  \node[panel] at (0,-68) {(a) $C_D$, $C_\sigma$};
\end{scope}
\begin{scope}[shift={(147,0)}]
  \draw[heavy] (-58,24) -- (-30,0);
  \draw[heavy] (30,0) -- (58,24);
  \draw[light,fermion=0.3] (-30,0) .. controls (-15,27) and (15,27) .. (30,0);
  \draw[light,fermion=0.65] (-30,0) -- (30,0);
  \draw[light,fermion=0.54] (30,0) .. controls (15,-27) and (-15,-27) .. (-30,0);
  \draw[cut] (0,32) -- (0,-32);
  \weakvertex{-30}{0}\weakvertex{30}{0}
  \node[faheavy,anchor=south] at (-58,26) {$b$};
  \node[faheavy,anchor=south] at (58,26) {$b$};
  \node[anchor=east] at (-15,23) {$r$};
  \node[anchor=south] at (12,0.5) {$d'$};
  \node[anchor=north] at (-8,-23) {$\bar r'$};
  \draw[gluon] (-11.1,18) -- (-17,48);
  \draw[gluon] (11.1,18) -- (17,48);
  \strongvertex{-11.1}{18}\strongvertex{11.1}{18}\bgfield{-17}{48}\bgfield{17}{48}
  \node[fagluon,anchor=east] at (-19,32) {$g$};
  \node[fagluon,anchor=west] at (19,32) {$g$};
  \node[panel] at (0,-68) {(b) $\boldsymbol C_{GG}$, one line};
\end{scope}
\begin{scope}[shift={(294,0)}]
  \draw[heavy] (-58,24) -- (-30,0);
  \draw[heavy] (30,0) -- (58,24);
  \draw[light,fermion=0.3] (-30,0) .. controls (-15,27) and (15,27) .. (30,0);
  \draw[light,fermion=0.65] (-30,0) -- (30,0);
  \draw[light,fermion=0.54] (30,0) .. controls (15,-27) and (-15,-27) .. (-30,0);
  \draw[cut] (-16,31) -- (16,-31);
  \weakvertex{-30}{0}\weakvertex{30}{0}
  \node[faheavy,anchor=south] at (-58,26) {$b$};
  \node[faheavy,anchor=south] at (58,26) {$b$};
  \node[anchor=east] at (-15,23) {$r$};
  \node[anchor=south] at (12,0.5) {$d'$};
  \node[anchor=north] at (-8,-23) {$\bar r'$};
  \draw[gluon] (0,20.25) -- (0,48);
  \draw[gluon] (0,-20.25) -- (0,-48);
  \strongvertex{0}{20.25}\strongvertex{0}{-20.25}\bgfield{0}{48}\bgfield{0}{-48}
  \node[fagluon,anchor=west] at (5,40) {$g$};
  \node[fagluon,anchor=west] at (5,-40) {$g$};
  \node[panel] at (0,-68) {(c) $\boldsymbol C_{GG}$, two lines};
\end{scope}
\begin{scope}[shift={(441,0)}]
  \draw[heavy] (-58,24) -- (-33,5);
  \draw[heavy] (33,5) -- (58,24);
  \draw[light,fermion=0.5] (-33,5) .. controls (-17,30) and (13,30) .. (27,-5);
  \draw[light,fermion=0.6] (-27,-5) -- (33,5);
  \draw[light,fermion=0.54] (27,-5) .. controls (13,-30) and (-13,-30) .. (-27,-5);
  \currentvertex{-33}{5}\currentvertex{-27}{-5}\currentvertex{27}{-5}\currentvertex{33}{5}
  \node[faheavy,anchor=south] at (-58,26) {$b$};
  \node[faheavy,anchor=south] at (58,26) {$b$};
  \node[anchor=east] at (-17,23) {$r$};
  \node[anchor=south] at (4,1.5) {$d'$};
  \node[anchor=north] at (-8,-23) {$\bar r'$};
  \node[panel] at (0,-68) {(d) Fierz order};
\end{scope}
\path[use as bounding box] (-67.47,-80) rectangle (508.47,84);
\end{tikzpicture}%
}
\caption{Forward graphs of the two-quark coefficients for $b\to r\bar r'd'$, with the cut dotted. In
(d), the Dirac order used for (a)--(c) with the gluons not shown, each $\otimes$ is a current, two adjacent currents form one operator, and the right operator is
Fierzed, so that a single Dirac line runs $b\to r\to\bar r'\to d'\to b$. Crosses mark background gluons.}
\label{fig:two-quark-graphs}
\end{figure}

The coefficients $C_D$, $C_\sigma$ and $\boldsymbol C_{GG}$ come from the forward graph with one or two background
gluons on the quark lines of $b\to r\bar r'd'$ in figure~\ref{fig:two-quark-graphs}, whose only cut runs through the
three lines. We Fierz one of the two weak vertices, so that a single Dirac line runs
$b\to r\to\bar r'\to d'\to b$, as in figure~\ref{fig:two-quark-graphs}(d). We regulate the infrared with the light-quark masses on both sides of the matching, keep them
only in the logarithms and drop terms of order $m_q^2$, so the cut is finite in four dimensions. Its logarithms of the light masses cancel against those of the eyes in
table~\ref{darwin:eyes}, which bring in $l$. As the cut is finite at this order, the result is the same as
with the closed $\bar r'd'$ loop of ref.~\cite{Lenz:2020oce}.

The relation between $\langle Q_D\rangle_H$ and $\rho_D$ in eq.~\eqref{darwin:matrix-elements} follows
from the heavy-quark EOM. The operator of $\rho_D$ is
$[D_\mu,[D^2,D^\mu]]=-2[D_\mu,D_\nu][D^\mu,D^\nu]+ig_s\{D^\nu,[D^\mu,G_{\mu\nu}]\}$, whose first term gives
$r_G$. Applying $\slashed Db=-iMb$ on both sides of $\gamma^\nu$ in $Q_D$, with
$\gamma^\nu\gamma^\alpha=g^{\nu\alpha}-i\sigma^{\nu\alpha}$, turns $\langle Q_D\rangle_H$ into the second term
plus $P_D$, which gives
\begin{equation}
 \langle Q_D\rangle_H-2\rho_D=\frac{r_G}{M}-\frac12\langle P_D\rangle_H ,
 \label{darwin:qd-rhod}
\end{equation}
where $P_D$ comes from the $\sigma^{\nu\alpha}$ term. We keep $Q_D$, a four-quark operator by
eq.~\eqref{darwin:eom}, since $\rho_D$ would move part of $C_D\langle Q_D\rangle_H$ into dimension seven.

\subsection{Darwin coefficients}
\label{app:darwin}
As in ref.~\cite{Lenz:2020oce}, we give the coefficients $C_{X,w}^{(r\bar r'd')}$, $X=D,\sigma$, for each channel
$b\to r\bar r'd'$ and weak row $w$, without the weight $\omega_w$ and the CKM factor. The light quarks are
massless and the charm quarks carry $z$. For $b\to c\bar ud'$ they are
\begingroup
\allowdisplaybreaks
\begin{eqnarray}
 C_{D,22}^{(c\bar ud')} &=& -6\log z-\frac12(1-z^2)(5z^2-16z+17), \label{darwin:cu} \\
 C_{D,12}^{(c\bar ud')} &=& 4(1-z)^3[l-2\log(1-z)]-4(z^3-3z^2+1)\log z \nonumber \\
  && {}-\frac13(1-z)(5z^3-49z^2+41z-9), \nonumber \\
 C_{D,11}^{(c\bar ud')} &=& -6(1-z)^2(1+z)[l-2\log(1-z)]+6z^2(1-z)\log z \nonumber \\
  && {}+\frac12(1-z)^2(5z^2-20z-9), \nonumber \\
 C_{\sigma,22}^{(c\bar ud')} &=& -2\log z-\frac16(1-z)(9z^3-23z^2+13z+13), \nonumber \\
 C_{\sigma,12}^{(c\bar ud')} &=& -\frac83(1-z)(2+2z-z^2)[l-2\log(1-z)]-\frac43(2z^3-6z^2+1)\log z \nonumber \\
  && {}-\frac19(1-z)(9z^3-127z^2+173z+161), \nonumber \\
 C_{\sigma,11}^{(c\bar ud')} &=& -2(1-z)^2(1+2z)[l-2\log(1-z)]+2z^2(3-2z)\log z \nonumber \\
  && {}-\frac16(1-z)(9z^3-71z^2+49z+37). \nonumber
\end{eqnarray}
For $b\to u\bar cd'$ the rows $22$ and $11$ are both equal to $C_{X,11}^{(c\bar ud')}$, and
\begin{eqnarray}
 C_{D,12}^{(u\bar cd')} &=& -8(1-z)^2(1+z)[l-2\log(1-z)]-4(2z^3-2z^2-5z-2)\log z \nonumber \\
  && {}-\frac13(1-z)(5z^3-33z^2-15z-41), \label{darwin:uc} \\
 C_{\sigma,12}^{(u\bar cd')} &=& -\frac83(1-z)^2(1+2z)[l-2\log(1-z)]-\frac43(4z^3-6z^2+3)\log z \nonumber \\
  && {}-\frac19(1-z)(9z^3-103z^2+29z+149). \nonumber
\end{eqnarray}
For $b\to c\bar cd'$, with $\beta$ and $L_\beta$ of appendix~\ref{app:coefficients}, they are
\begin{eqnarray}
 C_{D,22}^{(c\bar cd')} &=& 6(10z^4+2z^3-2z^2-z+1)L_\beta+\frac{\beta}{2}(60z^3+22z^2-8z-17), \label{darwin:cc} \\
 C_{D,12}^{(c\bar cd')} &=& -4\beta[l+2\log z-4\log\beta]+4(10z^4+16z^3-4z^2+2z-3)L_\beta \nonumber \\
  && {}+\frac{\beta}{3}(60z^3+106z^2-46z+33), \nonumber \\
 C_{D,11}^{(c\bar cd')} &=& -6\beta[l+2\log z-4\log\beta]+12(5z^4+2z^3+z^2+2z-1)L_\beta \nonumber \\
  && {}+\frac{\beta}{2}(60z^3+34z^2-22z-9), \nonumber \\
 C_{\sigma,22}^{(c\bar cd')} &=& 2(18z^4+4z^3-6z^2+1)L_\beta+\frac{\beta}{6}(108z^3+42z^2-38z-13), \nonumber \\
 C_{\sigma,12}^{(c\bar cd')} &=& -\frac43(1+2z)\beta[l+2\log z-4\log\beta]+\frac83(9z^4+18z^3-3z^2+1)L_\beta \nonumber \\
  && {}-\frac{1}{9\beta}(432z^4+828z^3-730z^2-358z+125), \nonumber \\
 C_{\sigma,11}^{(c\bar cd')} &=& -2(1+2z)\beta[l+2\log z-4\log\beta]+4(9z^4+4z^3+3z^2-1)L_\beta \nonumber \\
  && {}-\frac{1}{6\beta}(432z^4+156z^3-386z^2-50z+37). \nonumber
\end{eqnarray}
\endgroup
The rows of $b\to u\bar ud'$ are those of eq.~\eqref{darwin:massless}. Summed over $d'=d,s$, with the weights
$(\omega_{22},\omega_{12},\omega_{11})=(c_2^2,c_1c_2,c_1^2)$, the coefficients are
\begin{eqnarray}
 |V_{cb}|^2C_X &=& \sum_w\omega_w\Bigl[|V_{cb}|^2\bigl(|V_{ud}|^2+|V_{us}|^2\bigr)C_{X,w}^{(c\bar ud')}
 +|V_{cb}|^2\bigl(|V_{cd}|^2+|V_{cs}|^2\bigr)C_{X,w}^{(c\bar cd')} \nonumber \\
 && {}+|V_{ub}|^2\bigl(|V_{cd}|^2+|V_{cs}|^2\bigr)C_{X,w}^{(u\bar cd')}
 +|V_{ub}|^2\bigl(|V_{ud}|^2+|V_{us}|^2\bigr)C_{X,w}^{(u\bar ud')}\Bigr] \label{darwin:channel-sum} \\
 && {}+\sum_{\ell=e,\mu,\tau}\bigl[|V_{cb}|^2C_X(b\to c\ell^-\bar\nu_\ell)+|V_{ub}|^2C_X(b\to u\ell^-\bar\nu_\ell)\bigr]. \nonumber
\end{eqnarray}
The semileptonic coefficients are
\begin{equation}
 C_X(b\to u\ell^-\bar\nu_\ell)=\frac13C_{X,22}^{(u\bar cd')}\Big|_{z\to\rho_\ell}, \qquad
 C_X(b\to c\ell^-\bar\nu_\ell)\Big|_{\rho_\ell=0}=\frac13C_{X,22}^{(c\bar ud')}, \label{darwin:sl}
\end{equation}
with $\rho_\ell=m_\ell^2/M^2$. For $\rho_\ell>0$ and $\Delta=\sqrt{(1-z-\rho_\ell)^2-4z\rho_\ell}$, the coefficients of
$b\to c\ell^-\bar\nu_\ell$ are
\begin{eqnarray}
 C_D(b\to c\ell^-\bar\nu_\ell) &=& 4(1-\rho_\ell)\log\frac{1+z-\rho_\ell+\Delta}{2\sqrt z}
  +4\rho_\ell^2(\rho_\ell-1+5z^2)\log\frac{1-z-\rho_\ell+\Delta}{2\sqrt{z\rho_\ell}} \nonumber \\
 && {}-\frac{\Delta}{6}\bigl[5z^3-11z^2+z+17+5\rho_\ell^3-29\rho_\ell^2+7\rho_\ell-35\rho_\ell z(\rho_\ell+z)+18\rho_\ell z\bigr], \nonumber \\
 C_\sigma(b\to c\ell^-\bar\nu_\ell) &=& \frac43\log\frac{1+z-\rho_\ell+\Delta}{2\sqrt z}
  +\frac43\rho_\ell^2(2\rho_\ell-3+9z^2)\log\frac{1-z-\rho_\ell+\Delta}{2\sqrt{z\rho_\ell}} \nonumber \\
 && {}-\frac{\Delta}{18}\bigl[9z^3-23z^2+13z+13+9\rho_\ell^3-59\rho_\ell^2 \nonumber \\
 && \hphantom{{}-\frac{\Delta}{18}\bigl[}{}+25\rho_\ell-63\rho_\ell z(\rho_\ell+z)+40\rho_\ell z\bigr]. \label{darwin:sl-massive}
\end{eqnarray}
The $C_1$ and $C_2$ of ref.~\cite{Lenz:2020oce} are our $c_2$ and $c_1$, and their $\log(\mu_0^2/m_b^2)$ is our $l$. Their
coefficients of $\rho_D$ are $\mathcal C_{\rho_D,11}=-\frac43C_{D,22}$, $\mathcal C_{\rho_D,12}=-2C_{D,12}$ and
$\mathcal C_{\rho_D,22}=-\frac43C_{D,11}$ in each channel.

\subsection{Two-field-strength coefficients}
\label{app:gg}
For $b\to c\bar ud'$ the coefficients are
\begingroup
\small
\allowdisplaybreaks
\begin{eqnarray}
 \boldsymbol C^{(c\bar ud')}_{GG,22}\cdot\boldsymbol r_{GG} &=& \frac{8}{3}\bigl[(1-z^3)\bigl(l-2\log(1-z)\bigr)-z^3\log z\bigr]\bigl(4r_E^{(1)}-r_G^{(1)}\bigr) \nonumber \\
  && {}-4\log z\,(4r_E-r_G-2s_E+s_B)+\frac{1-z}{9}\bigl[24(9z^3-11z^2-2z-2)r_E \nonumber \\
  && {}-3(27z^3-49z^2+23z-13)r_G+6(9z^3-11z^2-11z+25)s_E \nonumber \\
  && {}-3(27z^3-41z^2-5z+31)s_B+8(19z^2-5z+1)r_E^{(1)}-2(25z^2+z+7)r_G^{(1)}\bigr], \nonumber \\
 \boldsymbol C^{(c\bar ud')}_{GG,12}\cdot\boldsymbol r_{GG} &=& -\frac{8}{3}\bigl[l-2\log(1-z)\bigr]\bigl[4(1-z^3)(4r_E-r_G)+2(1-z)(z^2-2z-2)(2s_E-s_B)\bigr] \nonumber \\
  && {}+\frac{8}{3}\log z\,\bigl[(4z^3-1)(4r_E-r_G)+(2z^3-6z^2+1)(2s_E-s_B)\bigr] \nonumber \\
  && {}+\frac{2(1-z)}{9}\bigl[8(9z^3-49z^2+8z-4)r_E-(27z^3-185z^2+91z-77)r_G \nonumber \\
  && {}+2(9z^3-115z^2+149z+173)s_E-(27z^3-217z^2+191z+215)s_B\bigr], \nonumber \\
 \boldsymbol C^{(c\bar ud')}_{GG,11}\cdot\boldsymbol r_{GG} &=& 2(1-z)\bigl[l-2\log(1-z)\bigr]\bigl[-2(4z^2+z+1)(4r_E-r_G) \nonumber \\
  && {}+2(1-z)(2z+1)(2s_E-s_B)+(1+z)\bigl(4r_E^{(1)}-r_G^{(1)}\bigr)\bigr] \nonumber \\
  && {}+\log z\,\bigl[4z^2(4z-3)(4r_E-r_G)+4z^2(2z-3)(2s_E-s_B) \nonumber \\
  && {}-\frac{2}{3}(3z^2-1)\bigl(4r_E^{(1)}-r_G^{(1)}\bigr)\bigr]+\frac{1-z}{9}\bigl[24(9z^3-59z^2+16z+4)r_E \nonumber \\
  && {}-3(27z^3-169z^2+35z+11)r_G+6(9z^3-71z^2+49z+37)s_E \nonumber \\
  && {}-3(27z^3-125z^2+67z+55)s_B-8(5z^2-4z-4)r_E^{(1)} \nonumber \\
  && {}+2(5z^2-4z-13)r_G^{(1)}\bigr]. \label{gg:cu}
\end{eqnarray}
For $b\to c\bar cd'$, with $\beta$ and $L_\beta$ of appendix~\ref{app:coefficients}, they are
\begin{eqnarray}
 \boldsymbol C^{(c\bar cd')}_{GG,22}\cdot\boldsymbol r_{GG} &=& \frac{2}{3}\Bigl[\frac{4z^2-2z+1}{\beta}\bigl(l+2\log z-4\log\beta\bigr)+(4z^3+12z^2-1)L_\beta\Bigr]\bigl(4r_E^{(1)}-r_G^{(1)}\bigr) \nonumber \\
  && {}+4L_\beta\bigl[-4(36z^4+20z^3-6z^2-1)r_E+(54z^4+20z^3-6z^2-1)r_G \nonumber \\
  && {}-2(18z^4+16z^3-6z^2+1)s_E+(54z^4+16z^3-6z^2+1)s_B\bigr] \nonumber \\
  && {}+\frac{\beta}{3}\bigl[-16(54z^3+39z^2-4z+1)r_E+(324z^3+174z^2-34z+13)r_G \nonumber \\
  && {}-2(108z^3+114z^2-26z-25)s_E+(324z^3+150z^2-38z-31)s_B\bigr] \nonumber \\
  && {}-\frac{2}{9\beta}\bigl[8(12z^3-5z^2+25z-5)r_E^{(1)}-(24z^3-16z^2+71z-16)r_G^{(1)}\bigr], \nonumber \\
 \boldsymbol C^{(c\bar cd')}_{GG,12}\cdot\boldsymbol r_{GG} &=& \frac{8}{3}\bigl[l+2\log z-4\log\beta\bigr]\Bigl[-\frac{4z^2-2z+1}{\beta}(4r_E-r_G)+(2z+1)\beta(2s_E-s_B)\Bigr] \nonumber \\
  && {}+\frac{16}{3}L_\beta\bigl[-4(18z^4+39z^3+3z^2-1)r_E+(27z^4+48z^3+3z^2-1)r_G \nonumber \\
  && {}-2(9z^4+24z^3-3z^2+1)s_E+(27z^4+36z^3-3z^2+1)s_B\bigr] \nonumber \\
  && {}+\frac{2}{9\beta}\bigl[8(432z^4+900z^3-184z^2+89z-22)r_E \nonumber \\
  && {}-(1296z^4+2196z^3-518z^2+442z-113)r_G \nonumber \\
  && {}+2(432z^4+1116z^3-754z^2-418z+137)s_E \nonumber \\
  && {}-(1296z^4+1620z^3-982z^2-574z+179)s_B\bigr], \nonumber \\
 \boldsymbol C^{(c\bar cd')}_{GG,11}\cdot\boldsymbol r_{GG} &=& 4\bigl[l+2\log z-4\log\beta\bigr]\Bigl[-\frac{4z^2-2z+1}{\beta}(4r_E-r_G)+(2z+1)\beta(2s_E-s_B)\Bigr] \nonumber \\
  && {}+8L_\beta\bigl[-4(18z^4+8z^3+3z^2+1)r_E+(27z^4+8z^3+3z^2+1)r_G \nonumber \\
  && {}-2(9z^4+4z^3+3z^2-1)s_E+(27z^4+4z^3+3z^2-1)s_B\bigr] \nonumber \\
  && {}+\frac{8}{3}(2z^3-1)L_\beta\bigl(4r_E^{(1)}-r_G^{(1)}\bigr)+\frac{1}{3\beta}\bigl[16(216z^4+78z^3-61z^2+8z+2)r_E \nonumber \\
  && {}-(1296z^4+276z^3-358z^2+26z+11)r_G \nonumber \\
  && {}+2(432z^4+156z^3-386z^2-50z+37)s_E \nonumber \\
  && {}-(1296z^4+84z^3-566z^2-86z+55)s_B\bigr]+\frac{4\beta}{9}\bigl[2(12z^2+2z+13)r_E^{(1)} \nonumber \\
  && {}-(6z^2+z+11)r_G^{(1)}\bigr]. \label{gg:cc}
\end{eqnarray}
For $b\to u\bar ud'$ the rows $22$ and $11$ coincide, and
\begin{eqnarray}
 \boldsymbol C^{(u\bar ud')}_{GG,22}\cdot\boldsymbol r_{GG} &=& \frac{1}{3}\bigl[(32-48l)r_E-(11-12l)r_G+(74+24l)s_E-(55+12l)s_B\bigr] \nonumber \\
  && {}+\frac{2}{9}\bigl[4(1+12l)r_E^{(1)}-(7+12l)r_G^{(1)}\bigr], \nonumber \\
 \boldsymbol C^{(u\bar ud')}_{GG,12}\cdot\boldsymbol r_{GG} &=& \frac{2}{9}\bigl[16(1-15l)r_E+(53+60l)r_G+10(37+12l)s_E-(239+60l)s_B\bigr]. \label{gg:uu}
\end{eqnarray}
For $b\to u\bar cd'$ the rows $22$ and $11$ coincide, and
\begin{eqnarray}
 \boldsymbol C^{(u\bar cd')}_{GG,22}\cdot\boldsymbol r_{GG}
 &=& 4(1-z)\bigl[l-2\log(1-z)\bigr]\bigl[-(4z^2+z+1)(4r_E-r_G) \nonumber \\
 && {}+(1-z)(2z+1)(2s_E-s_B)\bigr] \nonumber \\
 && {}+4z^2\log z\,\bigl[(4z-3)(4r_E-r_G)+(2z-3)(2s_E-s_B)\bigr] \nonumber \\
 && {}+\frac{2}{3}\bigl[(1-z)(4z^2+z+1)\bigl[l-2\log(1-z)\bigr] \nonumber \\
 && {}+(3+3z^2-4z^3)\log z\bigr]\bigl(4r_E^{(1)}-r_G^{(1)}\bigr) \nonumber \\
 && {}+\frac{1-z}{9}\bigl[24(9z^3-59z^2+16z+4)r_E
 \nonumber \\
 && \hphantom{{}+\frac{1-z}{9}\bigl[}{}-3(27z^3-169z^2+35z+11)r_G \nonumber \\
 && \hphantom{{}+\frac{1-z}{9}\bigl[}{}+6(9z^3-71z^2+49z+37)s_E
 \nonumber \\
 && \hphantom{{}+\frac{1-z}{9}\bigl[}{}-3(27z^3-125z^2+67z+55)s_B \nonumber \\
 && \hphantom{{}+\frac{1-z}{9}\bigl[}{}+16(14z^2-7z+5)r_E^{(1)}
       -2(34z^2-17z+16)r_G^{(1)}\bigr], \nonumber \\
 \boldsymbol C^{(u\bar cd')}_{GG,12}\cdot\boldsymbol r_{GG}
 &=& \frac{16}{3}(1-z)\bigl[l-2\log(1-z)\bigr]\bigl[-(4z^2+z+1)(4r_E-r_G) \nonumber \\
 && {}+(1-z)(2z+1)(2s_E-s_B)\bigr] \nonumber \\
 && {}+\frac{8}{3}\log z\,\bigl[(8z^3-6z^2-3)(4r_E-r_G)
       +(4z^3-6z^2+3)(2s_E-s_B)\bigr] \nonumber \\
 && {}+\frac{2(1-z)}{9}\bigl[8(9z^3-142z^2+17z-16)r_E
 \nonumber \\
 && \hphantom{{}+\frac{2(1-z)}{9}\bigl[}{}-(27z^3-341z^2-41z-89)r_G \nonumber \\
 && \hphantom{{}+\frac{2(1-z)}{9}\bigl[}{}+2(9z^3-103z^2+29z+149)s_E
 \nonumber \\
 && \hphantom{{}+\frac{2(1-z)}{9}\bigl[}{}-(27z^3-157z^2+11z+203)s_B\bigr]. \label{gg:uc}
\end{eqnarray}
Per lepton species, with $\Delta$ of eq.~\eqref{darwin:sl-massive},
$b\to c\ell^-\bar\nu_\ell$ gives
\begin{eqnarray}
 \boldsymbol C^{(c\ell\bar\nu)}_{GG}\cdot\boldsymbol r_{GG}
 &=& \frac83\log\frac{1+z-\rho_\ell+\Delta}{2\sqrt z}\,(4r_E-r_G-2s_E+s_B) \nonumber \\
 && {}+\frac83\rho_\ell^2\log\frac{1-z-\rho_\ell+\Delta}{2\sqrt{z\rho_\ell}}\,\bigl[-4(18z^2+6z+4\rho_\ell-3)r_E+(27z^2+6z+4\rho_\ell-3)r_G \nonumber \\
 && {}-2(9z^2+6z+2\rho_\ell-3)s_E+(27z^2+6z+2\rho_\ell-3)s_B\bigr] \nonumber \\
 && {}+\frac{8\Delta}{9}\bigl[9z^3-11z^2-2z-2+9\rho_\ell^3-65\rho_\ell^2+10\rho_\ell \nonumber \\
 && \hphantom{{}+\frac{8\Delta}{9}\bigl[}{}-63\rho_\ell z(\rho_\ell+z)-2\rho_\ell z\bigr]r_E \nonumber \\
 && {}-\frac{\Delta}{9}\bigl[27z^3-49z^2+23z-13+27\rho_\ell^3-157\rho_\ell^2+11\rho_\ell \nonumber \\
 && \hphantom{{}+\frac{8\Delta}{9}\bigl[}{}-189\rho_\ell z(\rho_\ell+z)+32\rho_\ell z\bigr]r_G \nonumber \\
 && {}+\frac{2\Delta}{9}\bigl[9z^3-11z^2-11z+25+9\rho_\ell^3-83\rho_\ell^2+37\rho_\ell \nonumber \\
 && \hphantom{{}+\frac{8\Delta}{9}\bigl[}{}-63\rho_\ell z(\rho_\ell+z)-20\rho_\ell z\bigr]s_E \nonumber \\
 && {}-\frac{\Delta}{9}\bigl[27z^3-41z^2-5z+31+27\rho_\ell^3-113\rho_\ell^2+43\rho_\ell \nonumber \\
 && \hphantom{{}+\frac{8\Delta}{9}\bigl[}{}-189\rho_\ell z(\rho_\ell+z)+4\rho_\ell z\bigr]s_B. \label{gg:cl-massive}
\end{eqnarray}
Its limit $\rho_\ell\to0$ gives a massless lepton. For $b\to u\ell^-\bar\nu_\ell$ the coefficients are
\begin{eqnarray}
 \boldsymbol C^{(u\ell\bar\nu)}_{GG}\cdot\boldsymbol r_{GG}
 &=& \frac{4}{3}(1-\rho_\ell)\bigl[l-2\log(1-\rho_\ell)\bigr]\bigl[-(4\rho_\ell^2+\rho_\ell+1)(4r_E-r_G) \nonumber \\
 && {}+(1-\rho_\ell)(2\rho_\ell+1)(2s_E-s_B)\bigr] \nonumber \\
 && {}+\frac{4}{3}\rho_\ell^2\log\rho_\ell\,\bigl[(4\rho_\ell-3)(4r_E-r_G)+(2\rho_\ell-3)(2s_E-s_B)\bigr] \nonumber \\
 && {}+\frac{1-\rho_\ell}{9}\bigl[8(9\rho_\ell^3-59\rho_\ell^2+16\rho_\ell+4)r_E
 \nonumber \\
 && \hphantom{{}+\frac{1-\rho_\ell}{9}\bigl[}{}-(27\rho_\ell^3-169\rho_\ell^2+35\rho_\ell+11)r_G \nonumber \\
 && \hphantom{{}+\frac{1-\rho_\ell}{9}\bigl[}{}+2(9\rho_\ell^3-71\rho_\ell^2+49\rho_\ell+37)s_E
 \nonumber \\
 && \hphantom{{}+\frac{1-\rho_\ell}{9}\bigl[}{}-(27\rho_\ell^3-125\rho_\ell^2+67\rho_\ell+55)s_B\bigr]. \label{gg:ul}
\end{eqnarray}
\endgroup

\bibliographystyle{JHEP}
\bibliography{refs_clean}
\end{document}